\documentclass[%
 reprint,
amsmath,amssymb,
aps,
prb,
showkeys
]{revtex4-2}

\usepackage[utf8]{inputenc}
\usepackage[margin=1in]{geometry}
\usepackage{blindtext}
\usepackage[utf8]{inputenc}
\usepackage{braket}
\usepackage{amsmath} 
\usepackage{graphicx}
\usepackage{breqn}
\usepackage{amsmath}
\usepackage{amssymb}
\usepackage{amsthm}
\usepackage{linop}  
\usepackage{mathtools} 
\usepackage{comment}
\usepackage{placeins}
\usepackage{natbib} 
\usepackage{lipsum}
\usepackage{xcolor}
\usepackage[leftmargin=3em, rightmargin=2em]{quoting}
\usepackage{datetime2}

\makeatletter
\let\cat@comma@active\@empty
\makeatother

\newcommand{\ii}{\mathrm{i}}
\renewcommand{\refeq}[1]{Eq.~(\ref{eq:#1})}   
\newcommand{\reffig}[1]{Fig.~\ref{fig:#1}}
\newcommand{\refsec}[1]{Sec.~\ref{sec:#1}}

\begin{document}


\title{Helical propagation of Lieb-Robinson correlations in the XY chain with a transverse field }  

\author{Brendan J. Mahoney}
\affiliation{ 
Department of Electrical Engineering\\
University of Notre Dame\\
Notre Dame, IN~46556, USA
}%
\author{Craig S. Lent}
\affiliation{ 
Department of Electrical Engineering\\
Department of Physics and Astronomy\\
University of Notre Dame\\
Notre Dame, IN~46556, USA
}%


\begin{abstract}
The Lieb-Robinson (LR) correlation function is the norm of the commutator of operators acting on separate subsystems. It quantifies in a state-independent way the transport of specifically quantum correlations  through a composite system such as a qubit array. Using a newly developed method, we calculate the LR correlation function for  linear XY chains with a transverse field. The method enables calculation of long qubit chains. A helical correlation front moves down the chain at a speed given by the fastest quasiparticle group velocity. Behind the moving front, the correlations saturate to values dependent on the inter-qubit coupling and anisotropy. We can understand and predict these saturation values by mapping the many-body XY model onto a single-particle tight-binding model. The trapping of single-particle probability in a Majorana zero mode provides a qualitative explanation and a quantitative expression for the asymptotic values of the LR correlation.
\end{abstract}


\maketitle


\section{Introduction}
The question of how quantum correlations between systems develop and spread is one with both fundamental and practical significance. Lieb and Robinson quantified this spread in a  composite quantum system by considering two operators $\hat{A}_m$ and $\hat{B}_k$ which act locally on subsystems $m$ and $k$ respectively \cite{Lieb1972}. The first operator spreads in time according to the Heisenberg equation of motion,
\begin{equation}
    \hat{A}_m(t) = e^{i\hat{H}t/\hbar} \hat{A}_m(0) e^{-i\hat{H}t/\hbar}. 
    \label{eq:HeisenbergEofM}
\end{equation}
The Lieb-Robinson (LR) correlation function is then defined as
\begin{equation}
    C_{A,B}(t)= \left\| \, \left[\hat{A}_m(t),\hat{B}_k\right] \,\right\|.
    \label{eq:LRCdef0}
\end{equation}
For $m\ne k$, the two operators commute at time $t=0$ because they act on distinct subsystems.  As  $\hat{A}_m(t)$ expands under \refeq{HeisenbergEofM}, it can come to include operators on subsystem $k$. 
Thus $C_{A,B}(t)$ measures the spreading of
$\hat A_m(t)$ as detected by the local operator $\hat B_k$.
A nonzero commutator signals  that the two subsystems $m$ and $k$ are now  in quantum contact with each other. 

Under general locality conditions, Lieb and Robinson showed that the LR correlation function was subject to a bound of the form
\begin{equation}
    C_{A,B}(t) \le K e^{-\mu (d_{m,k} -v_{LR} t)},
    \label{eq:LRbound}
\end{equation}
where $d_{m,k}$ is an appropriate distance measure between the two subsystems and $v_{LR}$, the LR velocity, acts as a speed limit for quantum correlations. The quantities $K$ and $\mu$ depend on the details of the system. Outside the light-cone defined by the LR velocity, quantum correlations are exponentially suppressed. The interior of  the light cone defines the causally connected region. 

The correlation function $C_{A,B}$ is state-independent. It is determined only by  the operators $\hat{A}$, $\hat{B}$, and the Hamiltonian $\hat{H}$.  $C$  can be viewed as representing a limit on the propagation of quantum information from subsystem $m$  to subsystem $k$ after time $t$.  It is quite different from correlations defined by  expectation values of operators for a particular state, e.g., $\Braket{A(t)B(t)}-\Braket{A(t)}\Braket{B(t)}$. Nor is it limited to low-lying excitations; the full spectrum of the Hamiltonian is implicated in \refeq{LRCdef0} through \refeq{HeisenbergEofM}.

Arrays of qubits, or equivalently spins, are natural and technologically relevant systems in which to study this quantum propagation. The Pauli operators $X_j,Y_j$ and $Z_j$ acting on  each qubit $j$ are appropriate choices for evaluating $C$. The commutator of different Pauli operators (e.g., $[X,Y]$) has norm 2, so that is the maximum value  $C$ can take. 

A large body of work exists exploring the Lieb-Robinson approach \cite{Hastings2004, Hastings2006, Mahoney2022, Braida2023}. Direct evaluation of $C$ using \refeq{LRCdef0} is possible for systems of fairly modest size. Reference \cite{Luitz2020} uses advanced techniques to calculate correlations for systems of up to 22 qubits. The familiar exponential explosion in the dimension of the state space thwarts direct evaluation for large systems. 

Considerable progress has been made in \emph{bounding} the LR correlation function and LR velocity for various systems \cite{Wang2020,Lucas2021,Lucas2021b,Chen2023a,Bru2016}.
Calculation of such bounds has extended to systems with long-range interactions \cite{Foss2015,Lucas2020}, disordered systems \cite{Baldwin2023,Burrell2007,Hamza2012}, and systems in multiple dimensions \cite{Gorshkov2026}.

Here we calculate the values of the Lieb-Robinson correlation function, not its bounds, for a chain with nearest-neighbor coupling given by the XY model in a transverse field. We use a method that allows model-exact calculation of the values of $C$ without having to manipulate operators in the very large many-body state space. The method, called operator Pauli walks (OPW), was applied in reference \cite{Lent2024} to the Ising chain in a transverse field. It enables closed-form evaluation of correlations for hundreds or even thousands of qubits. The LR correlation function for disordered Ising chains was calculated in reference \cite{Mahoney2026}, which also established that the  OPW method could be formulated by expanding the operators in \refeq{LRCdef0} on a Majorana basis.

The Hamiltonian for the XY model in a transverse field is
\begin{align}
H_{XY}
&= -\frac{J}{2}\sum_{j=1}^{N_q-1}
\left[(1+\alpha)X_jX_{j+1}+(1-\alpha)Y_jY_{j+1}\right] \nonumber\\
&  \quad \quad \quad -h\sum_{j=1}^{N_q}Z_j.
\label{eq:xy_spin_hamiltonian}
\end{align}
Here $J$ is the nearest-neighbor inter-qubit coupling energy, $h$ is the transverse-field energy, 
$\alpha$ is the  anisotropy, and $N_q$ is the number of qubits in the chain. For quantum dot based qubits, the parameter $h$ can also be viewed as a kinetic energy (tunneling) term that enables individual qubit dynamics. The characteristic  time for the dynamics is 
\begin{equation}
\tau\equiv\pi \hbar/h.
\label{eq:tauDef}
\end{equation}
The dimensionless coupling $J'=J/h$  is useful for $h\neq0$ and expresses the ratio of the coupling strength between qubits to the intrinsic energy characterizing the dynamics of each qubit. 

The XY model generalizes the Ising model and reduces to it for $\alpha=1$. It  has  also been connected to semiconducting-superconducting Kitaev chain models \cite{Kitaev2001,MajoranaDasSarma2023}.

The next section defines the Majorana operators with the conventions we are using, and develops  key relations for what follows. 
In  \refsec{LRcorrelationsQuadratic} we find closed-form expressions for the Lieb-Robinson correlation functions for the general case of a Hamiltonian that is quadratic in the Majorana operators.
In \refsec{XYMajorana} we review the excitation spectrum and quasiparticle velocity for the XY model, and express the XY Hamiltonian  in the Majorana basis.
Section \ref{sec:XYCorrelation} applies the general results of \refsec{LRcorrelationsQuadratic} to the specific case of the XY model to calculate the LR correlations for various values of the Hamiltonian parameters $J, \alpha$, and  $h$.

Key features of the observed dynamic behavior of the LR correlation functions are (a) the helical propagation of correlations down the chain at the speed of the fastest quasiparticles, and (b) the saturation of the value of the correlation functions at longer times. 
To understand this saturation, we  first map the many-body chain to a single-particle system in \refsec{MapToSingleParticle}. We then solve for the Majorana zero modes of this single-particle system in \refsec{MajoranaZeroModes}. 
Combining the results of these two sections yields an understanding of the origins of the saturation behavior and simple expressions for these saturation limits. This analysis is in \refsec{CorrelationSat}. 
The field-free ($h=0$) case needs to be handled separately  to avoid singularities in the expressions derived for finite $J'$; this is covered in \refsec{SatZeroField}. We conclude with a discussion of our results in \refsec{Discussion}.

\section{The Majorana basis \label{sec:MajoranaBasis} }

\subsection{Majorana definition and properties \label{sec:MajoranaDefs}}

We define  $N=2N_q$ Majorana operators $\gamma_j$, one with an odd index and one with an even index for  each qubit $k$. They are defined by

\begin{align}
P_k&\equiv \prod_{j<k} Z_j, \quad\quad P_1=I\\
\gamma_{2k-1}&\equiv P_k X_k,\quad\quad\gamma_{2k}\equiv P_kY_k.
\label{eq:majDef}
\end{align}

\noindent Each operates on the Hilbert space of the full  chain, so each can be represented as a matrix of size $2^{N_q} \times 2^{N_q}$.

The Majoranas satisfy 
\begin{align}
\gamma_{k}^2&=I, \quad\quad \gamma_k=\gamma_k^{\dagger},\\
\{\gamma_i, \gamma_j\} &= 2\delta_{i,j}I, \\
[\gamma_m, \gamma_n] &=  2 \gamma_m \gamma_n, \quad m\neq n,\\
[\gamma_j \gamma_k, \gamma_{\ell} ] &= 2\delta_{\ell,k}\gamma_j - 2\delta_{\ell, j}\gamma_k.
\label{eq:commutatorGammaGamma}
\end{align}

\noindent Since $P_k^2=1$, we can invert \refeq{majDef} to obtain
\begin{equation}
X_k=P_k\gamma_{2k-1},
\qquad
Y_k=P_k\gamma_{2k}.
\label{eq:XYinGammas}
\end{equation}

\noindent Note that $X_1=\gamma_1$ and $Y_1=\gamma_2$. 
\noindent We also have
\begin{equation}
\gamma_{2j-1} \gamma_{2j} = P_j X_j P_j Y_j =X_j Y_j =\ii Z_j
\end{equation}
so
\begin{equation}
Z_j=-\ii \gamma_{2j-1} \gamma_{2j}.
\label{eq:ZinGammas}
\end{equation}

\noindent Using \refeq{ZinGammas},
we can write
\begin{align}
P_k &= \prod_{\ell<k}Z_\ell \\ &=\prod_{\ell=1}^{k-1}
\left( -i\gamma_{2\ell-1}\gamma_{2\ell} \right).
\end{align}

\noindent Therefore
\begin{align}
P_k&=(-i)^{k-1}
\gamma_1\gamma_2\gamma_3\gamma_4
\cdots
\gamma_{2k-3}\gamma_{2k-2},
\end{align}
and from \refeq{XYinGammas} it follows that we can write $X_k$ as the index-ordered Majorana string
\begin{equation}
X_k = (-i)^{k-1} \gamma_1\gamma_2\cdots\gamma_{2k-2}\gamma_{2k-1}.
\label{eq:XkMajoranaString}
\end{equation}

\noindent Similarly,
\begin{equation}
Y_k=(-i)^{k-1} \gamma_1\gamma_2\cdots\gamma_{2k-2}\gamma_{2k}.
\label{eq:YkMajoranaString}
\end{equation}
\noindent The only difference between \refeq{XkMajoranaString} and \refeq{YkMajoranaString} is the final Majorana.
\noindent We define the Majorana support sets for $X$ and $Y$,
\begin{equation}
S_X(k)=\{1,2,\ldots,2k-1\},
\label{eq:SX}
\end{equation}
and
\begin{equation}
S_Y(k)=\{1,2,\ldots,2k-2,2k\}.
\label{eq:SY}
\end{equation}

The full set of index-ordered Majorana strings
forms an orthonormal basis for the whole operator space using the normalized Frobenius inner product, 
\begin{equation}
\braket{\mathcal{O}_1,\mathcal{O}_2}= \frac{1}{2^{N_q}} 
{\rm{Tr}}(\mathcal{O}_1^{\dagger}\mathcal{O}_2),
\end{equation}
with the induced norm $\|\mathcal{O}\|=\sqrt{\braket{\mathcal{O},\mathcal{O}}}$. Two Majorana strings which differ in any index are orthogonal. 

It will be useful for what follows to establish the values of the commutators 
$[\gamma_m, X_k]$ and $[\gamma_m, Y_k]$ for any $m$ and $k$. 
We can see in \refeq{XkMajoranaString} and \refeq{YkMajoranaString} that  both $X_k$ and $Y_k$ are odd-length Majorana strings.  A single Majorana $\gamma_m$ commutes with such a string if $m$ is in the string's support and anticommutes with the string if $m$ is outside the support. Therefore,
\begin{equation}
[\gamma_m,X_k]=
\begin{cases}
0, & m\in S_X(k)\\
2\gamma_mX_k, & m\notin S_X(k),
\end{cases}
\label{eq:ComGammaXk}
\end{equation}

\begin{equation}
[\gamma_m,Y_k]=
\begin{cases}
0, & m\in S_Y(k)\\
2\gamma_m Y_k, & m\notin S_Y(k).
\end{cases}
\label{eq:ComGammaYk}
\end{equation}

\noindent The complements of the support sets are
\begin{align}
m\notin S_X(k)
\;  &\leftrightarrow \  m\ge 2k,\; \text{and}\\
m\notin S_Y(k) 
\; &\leftrightarrow \ m=2k-1,\;\text{or}\;  m\ge 2k+1. 
\end{align}

\subsection{Quadratic Hamiltonians \label{sec:QuadraticHamiltonians}}
The XY model is a particular case of Hamiltonians that are quadratic in the Majorana operators. Before examining the XY results in detail, we first establish the results for the more general case. Such a quadratic Hamiltonian can be written 
\begin{equation}
H=\frac{\ii}{4}\sum_{m,n=1}^{N}\mathcal{A}_{mn}\gamma_m\gamma_n,
\label{eq:HquadraticA}
\end{equation}

\noindent where $\mathcal{A}$ is the adjacency matrix,  or equivalently

\begin{equation}
H=\frac{\ii}{4}\vec{\gamma}^{T}\mathcal{A}\vec{\gamma} ,
\qquad
\vec{\gamma}=
\begin{pmatrix}
\gamma_1\\
\gamma_2\\
\vdots\\
\gamma_{2N_q}
\end{pmatrix}.
\end{equation}
 $\mathcal{A}$ is a real antisymmetric matrix, so $H$ is Hermitian. 

The Heisenberg equation of motion for $\gamma_\ell$ is
\begin{equation}
    \frac{d \gamma_\ell(t)}{dt}= \frac{\ii}{\hbar} [H,\gamma_\ell(t)]
    \label{eq:GammaEqOfMotion1}
\end{equation}

\noindent We can evaluate the commutator of a Majorana with the Hamiltonian using \refeq{commutatorGammaGamma},
\begin{align}
[H,\gamma_\ell]&= \frac{\ii}{4} 
\sum_{j,k=1}^{2N_q} \mathcal{A}_{jk}[\gamma_j \gamma_k,\gamma_\ell]\\
&= -\ii \sum_{j=1}^{2N_q} \mathcal{A}_{\ell j}\gamma_j.
\end{align}

\noindent Therefore \refeq{GammaEqOfMotion1} becomes

\begin{equation}
\frac{d \gamma_\ell}{dt}= \frac{1}{\hbar}
\sum_{j} \mathcal{A}_{\ell j} \gamma_j,
\label{eq:LinearMajoranaSubspace}
\end{equation}

\noindent or, using the vector of operators
\begin{equation}
\frac{d \vec{\gamma}}{dt}= \frac{1}{\hbar}  \mathcal{A} \vec{\gamma}.
\end{equation}
We can write the solution as
\begin{equation}
    \vec{\gamma}(t)=e^{(\mathcal{A}/\hbar)t} \vec{\gamma}(0).
    \label{eq:vecGammaOfTime}
\end{equation}

It is useful to define the time evolution matrix $R(t)$ as
\begin{equation}
    R(t)=e^{(\mathcal{A}/\hbar)t},
    \label{eq:Rdef}
\end{equation}
so
\begin{equation}
    \vec{\gamma}(t)=R(t)\, \vec{\gamma}(0),
\end{equation}
or equivalently,
\begin{equation}
    \gamma_k(t)=\sum_m R_{km}(t)\,\gamma_m.
\end{equation}
$R$ is a $2N_q \times 2N_q$ real orthogonal matrix. This is an essential feature of quadratic Hamiltonians: the time evolution of a Majorana is a linear combination of single Majoranas. No higher-order Majorana products occur.
\noindent In particular, the time evolution of the X and Y operators on the first qubit is given by
\begin{align}
X_1(t)=\gamma_1(t) &= \sum_{m=1}^{N}R_{1,m}(t)\gamma_m \label{eq:X1ofT}\\
Y_1(t)=\gamma_2(t) &=\sum_{m=1}^{N}R_{2,m}(t)\gamma_m. \label{eq:Y1ofT}
\end{align}

\section{Lieb-Robinson correlations for quadratic Hamiltonians \label{sec:LRcorrelationsQuadratic}}
\begin{figure}[!tbp]
    \centering
    \includegraphics[width=\columnwidth]{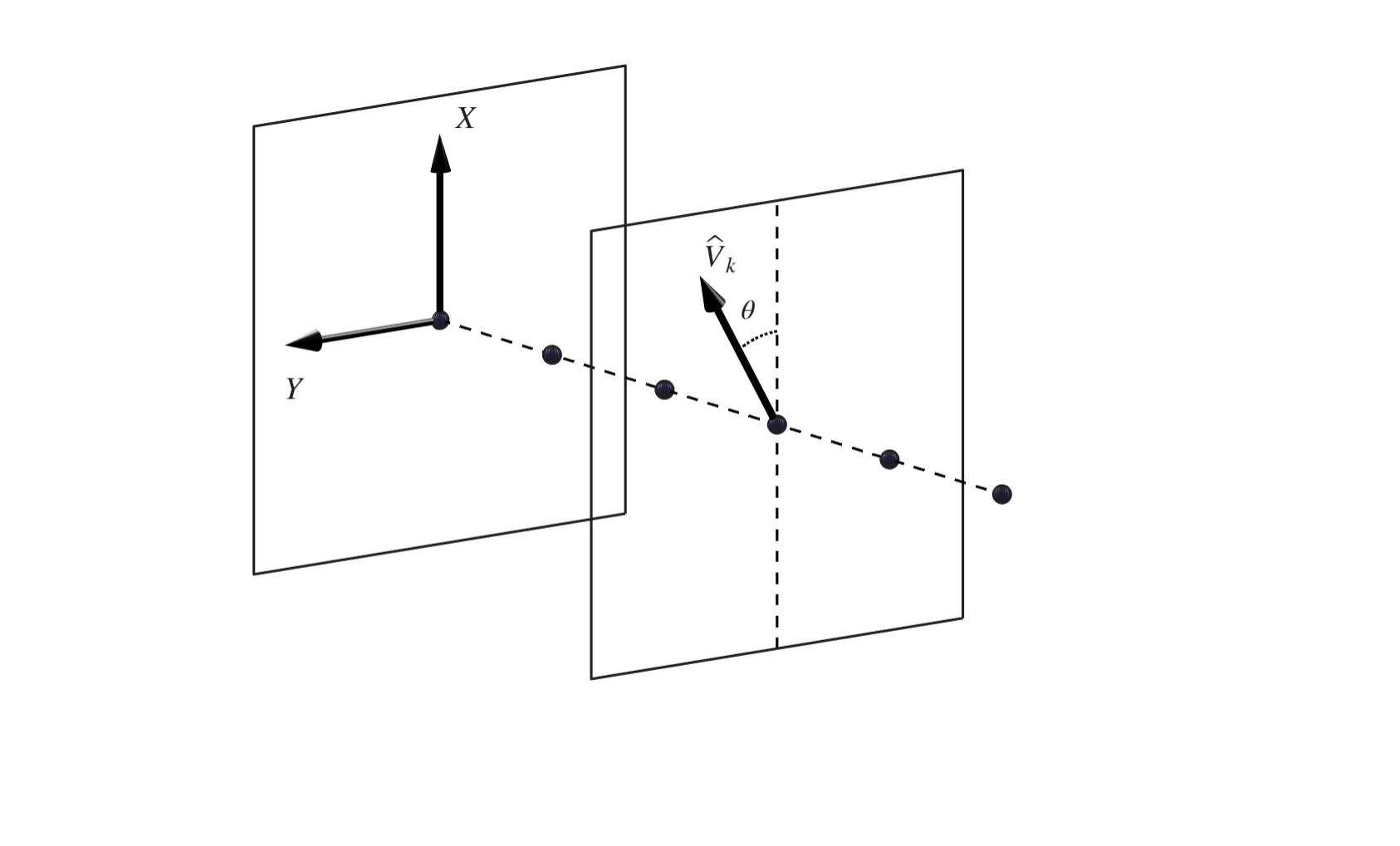}
    \caption{Schematic of operator geometry on the qubit chain. The Pauli operators $X_1$ and $Y_1$ operate on qubit 1 at $t=0$.  The operator $\widehat{V}_k(\theta)$ is a vector Pauli operator on qubit $k$, oriented in the direction $\theta$ from the x axis.
    }
    \label{fig:XYVgeometry}
\end{figure}

We  first define an operator $\widehat{V}_k(\theta)$ which operates on qubit $k$ as
\begin{equation}
    \widehat{V}_k(\theta) \equiv 
    \cos\theta \ X_k + \sin\theta \ Y_k. 
    \label{eq:VhatDef}
\end{equation}
Figure \ref{fig:XYVgeometry} shows schematically the relationship between $X_1$ and $Y_1$ at qubit $1$, which we can think of  as the ``source'' operators at the boundary and  $\widehat{V}_k(\theta)$ at qubit $k$, which we think of as the ``detector'' operator.

We then define two  Lieb-Robinson operators,
\begin{equation}
    \widehat{C}^X_k(\theta,t) \equiv [X_1(t), \widehat{V}_k(\theta)],
    \label{eq:CXhatDef}
\end{equation}
and
\begin{equation}
    \widehat{C}^Y_k(\theta,t) \equiv [Y_1(t), \widehat{V}_k(\theta)].
        \label{eq:CYhatDef}
\end{equation}
These operators, and their norms which we will evaluate below, capture the degree of non-commutativity between the operators at the two sites (1 and $k$) and the dependence on the detector angle $\theta$. We will focus first on $\widehat{C}^X_k(\theta, t)$ after which the corresponding results for $\widehat{C}^Y_k(\theta, t)$ will be straightforward.

From the definition 
\begin{align}
\widehat{C}^X_k(\theta,t) &= \cos\theta\,\left[X_1(t), X_k \right] \nonumber \\
            &\quad\; + \sin\theta\,\left[X_1(t), Y_k \right]
\label{eq:CXkThetaDef2}
\end{align}

\noindent To evaluate $[X_1(t),X_k]$ we use  \refeq{X1ofT} and 
\refeq{ComGammaXk}:
\begin{align}
    \left[X_1(t), X_k \right] &=\left[
\left(\sum_{m=1}^{N}R_{1m}(t)\gamma_m \right), X_k
\right] \nonumber\\
&= \sum_{m=1}^{N}R_{1m}(t)[\gamma_m,X_k] \nonumber\\
    &= 2\sum_{m\notin S_X(k)}R_{1m}(t)\gamma_mX_k \nonumber\\
     &= 2\sum_{m=2k}^{N} R_{1m}(t)\gamma_m X_k  
    \label{eq:ComX1Xk}
\end{align}

\noindent To evaluate  $\left[X_1(t), Y_k \right]$, we use \refeq{X1ofT} and \refeq{ComGammaYk} to similarly obtain
\begin{align}
    \left[X_1(t), Y_k \right] 
&= \sum_{m=1}^{N}R_{1m}(t)[\gamma_m,Y_k] \nonumber\\
    &= 2\sum_{m\notin S_Y(k)}R_{1m}(t)\gamma_m Y_k \nonumber\\
     &= 2R_{1,2k-1}(t) \gamma_{2k-1} Y_k \nonumber\\
    & \quad+  2\sum_{m=2k+1}^{N} R_{1m}(t)\gamma_m Y_k. 
    \label{eq:ComX1Yk}
\end{align}

Inserting \refeq{ComX1Xk} and \refeq{ComX1Yk} into \refeq{CXkThetaDef2}, we obtain
\begin{align}
\widehat{C}^X_k(\theta,t) &= 2\cos\theta \sum_{m=2k}^{N}
R_{1m}(t)\gamma_mX_k \nonumber \\
&\quad + 2\sin\theta\,R_{1,2k-1}(t)\gamma_{2k-1}Y_k \nonumber \\
&\quad +
2\sin\theta \sum_{m=2k+1}^{N} R_{1m}(t)\gamma_mY_k .
\end{align}

\noindent Now isolate the $m=2k$ term from the first sum:
\begin{align}
\widehat{C}^X_k(\theta,t)
&= 2\cos\theta\,R_{1,2k}(t)\gamma_{2k}X_k \nonumber \\
& + 2\sin\theta\,R_{1,2k-1}(t)\gamma_{2k-1}Y_k \nonumber \\
& + 2\sum_{m=2k+1}^{N} R_{1m}(t)
\left[ \cos\theta\,\gamma_mX_k + \sin\theta\,\gamma_mY_k \right].
\label{eq:CXkOpThetaV1}
\end{align}

The first two (boundary) terms are not independent. From \refeq{XkMajoranaString} and \refeq{YkMajoranaString},
\begin{align}
  X_k \gamma_{2k}&= (-i)^{k-1} \gamma_1\gamma_2\cdots\gamma_{2k-2}\gamma_{2k-1} \gamma_{2k}\\
  Y_k \gamma_{2k-1} &= (-i)^{k-1}
\gamma_1\gamma_2\cdots\gamma_{2k-2}\gamma_{2k} \gamma_{2k-1}\nonumber\\
&= -(-i)^{k-1}
\gamma_1\gamma_2\cdots\gamma_{2k-2}\gamma_{2k-1}\gamma_{2k}.
\end{align}
So 
\begin{equation}
X_k \gamma_{2k} = -Y_k \gamma_{2k-1},
\end{equation}
or, by anticommuting the Majorana through the whole $X$ or $Y$ string,
\begin{equation}
\gamma_{2k} X_k = -\gamma_{2k-1}Y_k.
\label{eq:boundaryIdentity}
\end{equation}

\noindent Therefore the two boundary terms in \refeq{CXkOpThetaV1} combine to yield
\begin{align}
 2\left[ \sin\theta\,R_{1,2k-1}(t) -\cos\theta\,R_{1,2k}(t) \right] \gamma_{2k-1}Y_k.
\end{align}

\noindent Hence \refeq{CXkOpThetaV1} becomes
\begin{equation} 
\begin{array}{l} 
\!\!\widehat{C}^X_k(\theta,t) = \\
\;\;\; 2\left[ \sin\theta\,R_{1,2k-1}(t) - \cos\theta\,R_{1,2k}(t) \right] \gamma_{2k-1}Y_k \\ 
\; + 2\sum\limits_{m=2k+1}^{N} R_{1m}(t) \left[ \cos\theta\,\gamma_m X_k + \sin\theta\,\gamma_m Y_k \right]. 
\end{array} 
\label{eq:CXkOpThetaV2} 
\end{equation}

We define the correlation functions $C^X_k(\theta, t)$ and $C^Y_k(\theta, t)$ as the normalized Frobenius norms of the corresponding operators so
\begin{equation}
    C^X_k(\theta, t) \equiv \left\|\,[X_1(t),\widehat{V}_k(\theta)]\,\right\|
    \label{eq:CXkDef}
\end{equation}
and
\begin{equation}
    C^Y_k(\theta, t) \equiv \left\|\,[Y_1(t),\widehat{V}_k(\theta)]\, \right\|.
    \label{eq:CYkDef}
\end{equation}
Note in \refeq{CXkOpThetaV2} that the Majorana strings $\gamma_{2k-1} Y_k$, $\gamma_m X_k$, and $\gamma_m Y_k $ are all mutually orthogonal. 
Therefore all the cross terms vanish and we have
\begin{align}
    \left( C^X_k(\theta, t) \right)^2 & = ||\widehat{C}^X_k(\theta,t) ||^2\nonumber\\
    &= 4\left| \sin\theta\,R_{1,2k-1}(t) - \cos\theta\,R_{1,2k}(t) \right|^2 \nonumber\\
&\quad + 4\sum_{m=2k+1}^{N} |R_{1m}(t)|^2
\left( \cos^2\theta+\sin^2\theta \right).
\end{align}

Comparing \refeq{X1ofT} and \refeq{Y1ofT}, we see that the derivation for   $C^Y_k(\theta, t)$ will follow the same path, differing only in that row 2 of the matrix $R$, rather than row 1, is involved. These results can be summarized below:
\begin{widetext}
\begin{align}
C^X_k(\theta,t) &= 2\sqrt{
\left| \sin\theta\,R_{1,2k-1}(t) - \cos\theta\,R_{1,2k}(t) \right|^2
+ \sum_{m=2k+1}^{N} |R_{1,m}(t)|^2
},\nonumber\\
C^Y_k(\theta,t) &= 2\sqrt{
\left| \sin\theta\,R_{2,2k-1}(t) - \cos\theta\,R_{2,2k}(t) \right|^2
+ \sum_{m=2k+1}^{N} |R_{2,m}(t)|^2
},
\quad\quad R(t)=e^{(\mathcal{A}/\hbar)t}.
\label{eq:CXYgeneral}
\end{align}
\end{widetext}
Note that $R$ is real, so the absolute squares in the above can be read as ordinary squares.  We emphasize that these expressions are for any Hamiltonian that is quadratic in the Majorana operators.


\section{XY model \label{sec:XYMajorana}}

\subsection{Quasiparticle excitations}

The standard treatment for calculating the quasiparticle energies for the XY model given by \refeq{xy_spin_hamiltonian}  is to perform Jordan--Wigner and Bogoliubov transformations \cite{Lieb1961,Sachdev2011, Igloi2012, Igloi2023} which yield the  quasiparticle excitation energies
\begin{equation}
\varepsilon(q)
=2\sqrt{\big[h-J\cos(q)\big]^2
+J^2\alpha^2\sin^2(q)}.
\label{eq:EqDispersion}
\end{equation}

We set the lattice spacing to unity and treat the dimensionless wavenumber $q\in [-\pi, \pi]$  as continuous in the long chain limit.  The quasiparticle group velocity is then given by $v=(1/\hbar)\, \partial \varepsilon/\partial q$. For $h\ne 0$,  scaling the velocity using \refeq{tauDef} gives
\begin{equation}
\frac{v_{\mathrm g}(q)\tau}{2\pi}
=J'\, \frac{\sin(q)\left[h-J(1-\alpha^2)\cos(q)\right]}
      {\sqrt{\big[h-J\cos(q)\big]^2+J^2\alpha^2\sin^2(q)}}.
\label{eq:group-velocity}
\end{equation}

\noindent The velocity of the fastest quasiparticle is
\begin{equation}
v =\max_q |v_{\mathrm g}(q)|.
\label{eq:maximum-speed}
\end{equation}

\begin{figure}[htb]
    \centering
    \includegraphics[width=\columnwidth]{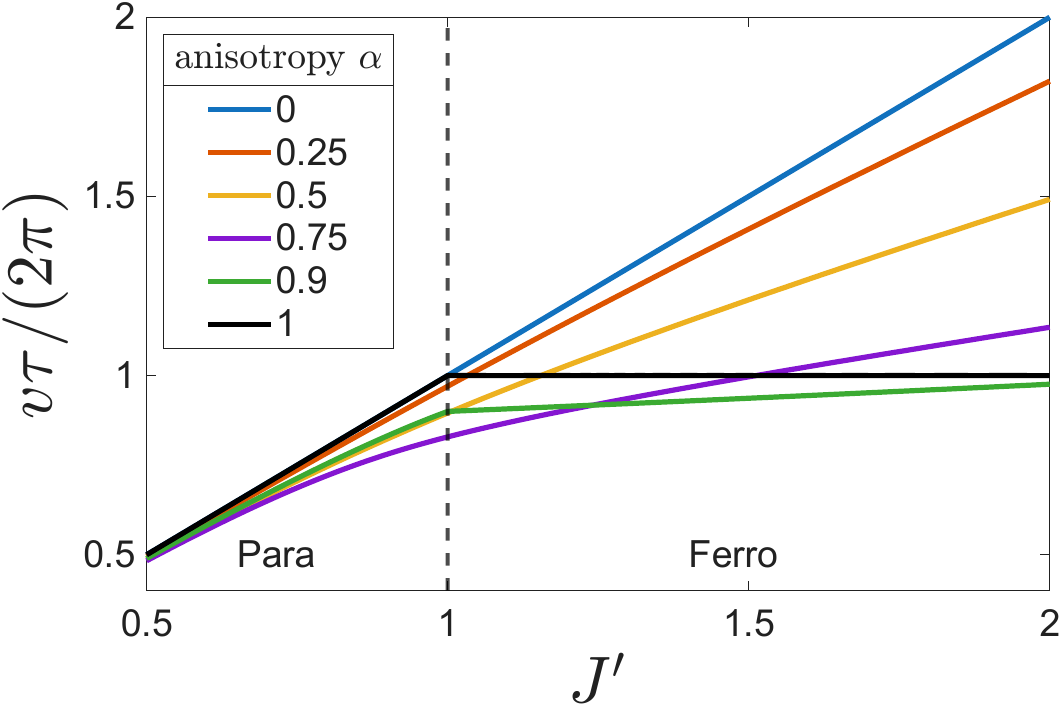}
    \caption{Velocity of the fastest quasiparticle for the XY model. 
    }
    \label{fig:XYchainVelocity}
\end{figure}

Figure \ref{fig:XYchainVelocity} shows this velocity as a function of $J'$ for various values of the anisotropy parameter $\alpha$. For the Ising limit when $\alpha=1$, the velocity saturates at the quantum phase transition between the paramagnetic and ferromagnetic phase ($J'=1$). For all other values of $\alpha$, the velocity increases with increasing coupling $J'$. The ferromagnetic label applies to $\alpha>0$. The isotropic XY chain is gapless for $J'>1$.

\subsection{Hamiltonian in Majorana basis}

The spin product terms appearing
in \refeq{xy_spin_hamiltonian} are
\begin{align}
X_jX_{j+1}&=-i\gamma_{2j}\gamma_{2j+1},\\
Y_jY_{j+1}&=+i\gamma_{2j-1}\gamma_{2j+2}.
\label{eq:XYZforXYHamiltonian}
\end{align}
The XY Hamiltonian can then be written in the Majorana basis as
\begin{equation}
\begin{array}{l}
H_{XY} = \frac{iJ}{2}\sum\limits_{j=1}^{N_q-1}
\left[  (1+\alpha)\gamma_{2j}\gamma_{2j+1} \right.\\
\qquad\qquad\qquad \left.- (1-\alpha)\gamma_{2j-1}\gamma_{2j+2}
\right]\\
\qquad\qquad + ih\sum\limits_{j=1}^{N_q} \gamma_{2j-1}\gamma_{2j}.
\end{array}
\label{eq:HinGammas}
\end{equation}

The XY Hamiltonian given by \refeq{HinGammas} can be put in the quadratic form of \refeq{HquadraticA}.  The corresponding antisymmetric matrix $\cal{A}$ has non-zero upper-triangular  elements 
\begin{align}
\mathcal{A}_{2j-1,2j}&=2h \nonumber\\
\mathcal{A}_{2j,2j+1}&=J(1+\alpha) \nonumber\\
\mathcal{A}_{2j-1,2j+2}&=-J(1-\alpha),
\label{eq:nonZeroA}
\end{align}
with the lower-triangle elements given by the antisymmetry condition.

Thus, explicitly,
\begin{widetext}
\begin{equation}
\mathcal{A}
=
\begin{pmatrix}
0 & 2h & 0 & -J(1-\alpha) & 0 & 0 & \cdots \\
-2h & 0 & J(1+\alpha) & 0 & 0 & 0 & \cdots \\
0 & -J(1+\alpha) & 0 & 2h & 0 & -J(1-\alpha) & \cdots \\
J(1-\alpha) & 0 & -2h & 0 & J(1+\alpha) & 0 & \cdots \\
0 & 0 & 0 & -J(1+\alpha) & 0 & 2h & \cdots \\
0 & 0 & J(1-\alpha) & 0 & -2h & 0 & \cdots \\
\vdots & \vdots & \vdots & \vdots & \vdots & \vdots & \ddots
\end{pmatrix}.
\label{eq:AmatrixExplicit}
\end{equation}
\end{widetext}
The Lieb-Robinson correlation functions can then be evaluated by inserting this $\mathcal{A}$ into \refeq{CXYgeneral}.


\section{LR correlation for XY model \label{sec:XYCorrelation}}


We explore the behavior of the Lieb-Robinson correlation functions $C^X_k(\theta,t)$ and $C^Y_k(\theta,t)$ given by \refeq{CXYgeneral}. Recall that these correlation functions are defined by Eqs. (\ref{eq:VhatDef}), (\ref{eq:CXkDef}) and (\ref{eq:CYkDef}).

\subsection{Base case: $J'=1.5$, $\alpha=0.5$ \label{sec:BaseCase}}
\begin{figure}[tb]
    \centering
    \includegraphics[width=\columnwidth]{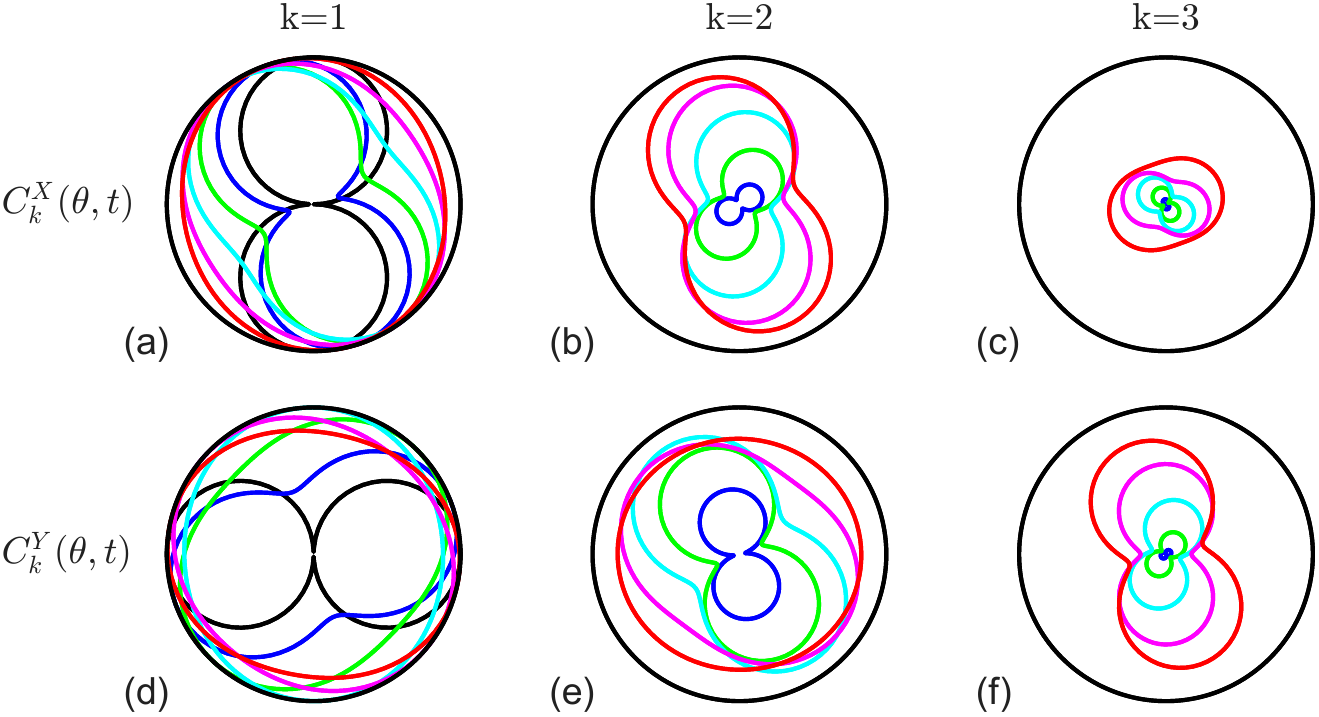}
    \caption{Snapshots of Lieb-Robinson correlation functions $C^X_k(\theta,t)$ (top row)  and $C^Y_k(\theta, t)$ (bottom row). The results shown are for an XY chain of $N_q=500$ qubits with $J' = 1.5$ and $\alpha=0.5$. The angle $\theta$ is measured counterclockwise from the positive horizontal axis  and the maximum radius  is $2$, corresponding to the maximum value of $C$.
    The correlation functions are evaluated at   $t/\tau$= $0$ (black), 0.05 (blue), 0.1 (green), 0.15 (cyan), 0.20 (magenta), and 0.25 (red). The qubit indices are $k=1,2,3$, for the first, second, and third columns respectively.
    For $k>1$, the correlation functions are zero at $t=0$, so there is no black curve.
    }
    \label{fig:XYAngular}
\end{figure}

We begin by considering a line with dimensionless coupling $J'=1.5$ and anisotropy parameter $\alpha=0.5$ as a base case, with variations considered below. The chain is  in the ferromagnetic phase with moderate anisotropy.  We examine the behavior at times, $0 \le t/\tau \le 1$, for the first three qubits in a line of $N_q=500$ qubits.  Figure \ref{fig:XYAngular} shows snapshots of $C^X_k(\theta,t)$ and $C^Y_k(\theta,t)$ at times $t/\tau$= $0$ (black), 0.05 (blue), 0.1 (green), 0.15 (cyan), 0.20 (magenta), and 0.25 (red) for qubits with index $k=1, 2, 3$. The angle $\theta$ is measured from the positive horizontal (x) axis. 

The correlation $C^X_1(\theta,t)$ at $t=0$ is shown by the black curve in \reffig{XYAngular}(a). The  function has a node at $\theta=0$ because $\widehat{V}_1(\theta=0)=X_1$ and $[X_1(0), X_1]=0$. The value increases with $\theta$, reaching the maximum value  at $\theta=\pi/2$ because $\widehat{V}_1(\pi/2)=Y_1 $ and $||\, [X_1(0), Y_1]\, || =2$. As time progresses the $C^X_1$ curve rotates counterclockwise and becomes a more uniform function of $\theta$. Similar behavior is seen for $C^Y_1(\theta,t)$ in \reffig{XYAngular}(d). Here though, the initial (black) curve has nodes at $\theta=\pm \pi/2$.

For the $k=2$ and $k=3$ qubits, both correlation functions are zero at $t=0$ because the Pauli operators on different sites commute; therefore, there are no black curves shown. In each case, the correlation function grows with time and the angular pattern of the correlations rotates counterclockwise. For the $k=2$ qubit, shown in Figs. \ref{fig:XYAngular}(b) and \ref{fig:XYAngular}(e), the early-time angular minima in the correlation pattern start near $\theta=\pi/2$ for $C^X$ and near $\theta=0$ for $C^Y$; this is opposite from the orientation of the pattern for the first qubit. For the $k=3$ qubit, shown in Figs. \ref{fig:XYAngular}(c) and \ref{fig:XYAngular}(f), the growth of the correlation is delayed from the $k=2$ qubit and the orientation of the angular lobes and minima is similar to that of the first qubit.

\begin{figure}[htb]
    \centering
    \includegraphics[width=\columnwidth]{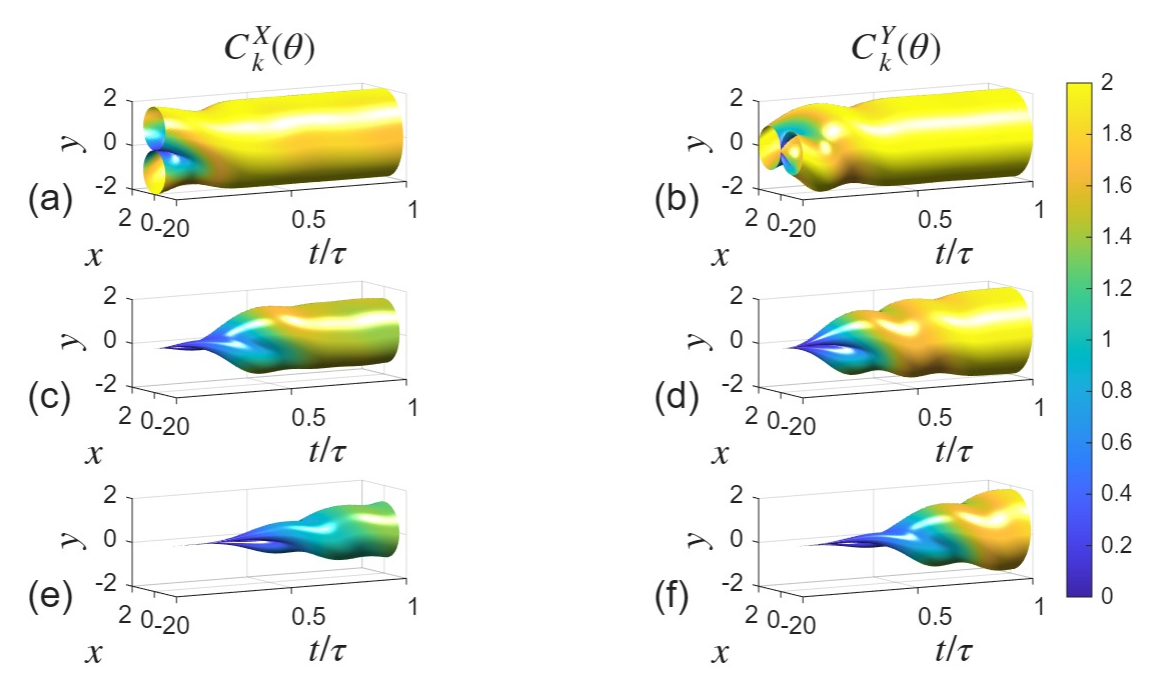}
    \caption{Time evolution of $C^X_k(\theta,t)$ (left column) and $C^Y_k(\theta,t)$ (right column) for an XY chain of $N_q=500$ qubits with $J' = 1.5$ and $\alpha=0.5$. 
    The top, middle, and bottom rows show $k=1,3,5$, respectively.}
    \label{fig:CXYofT_Jp1p5_Nq50_Tf1_alpha0p5_k135}
\end{figure}

The growth of the two correlation functions over time is plotted in  \reffig{CXYofT_Jp1p5_Nq50_Tf1_alpha0p5_k135}, which shows the growth of $C^X_k(\theta, t)$ and $C^Y_k(\theta, t)$ for  qubits with indices $k=1,3,5$ over time $t/\tau\in[0,1]$. 
 
The figure shows the same general features as displayed in  \reffig{XYAngular}: the  rotation of the angular pattern of correlations forming helical shapes; the different orientations of the angular patterns for $C^X$ and $C^Y$; and  the sequential turn on of correlations for successive qubits down the chain.

\begin{figure}[htb]
    \centering
    \includegraphics[width=\columnwidth]{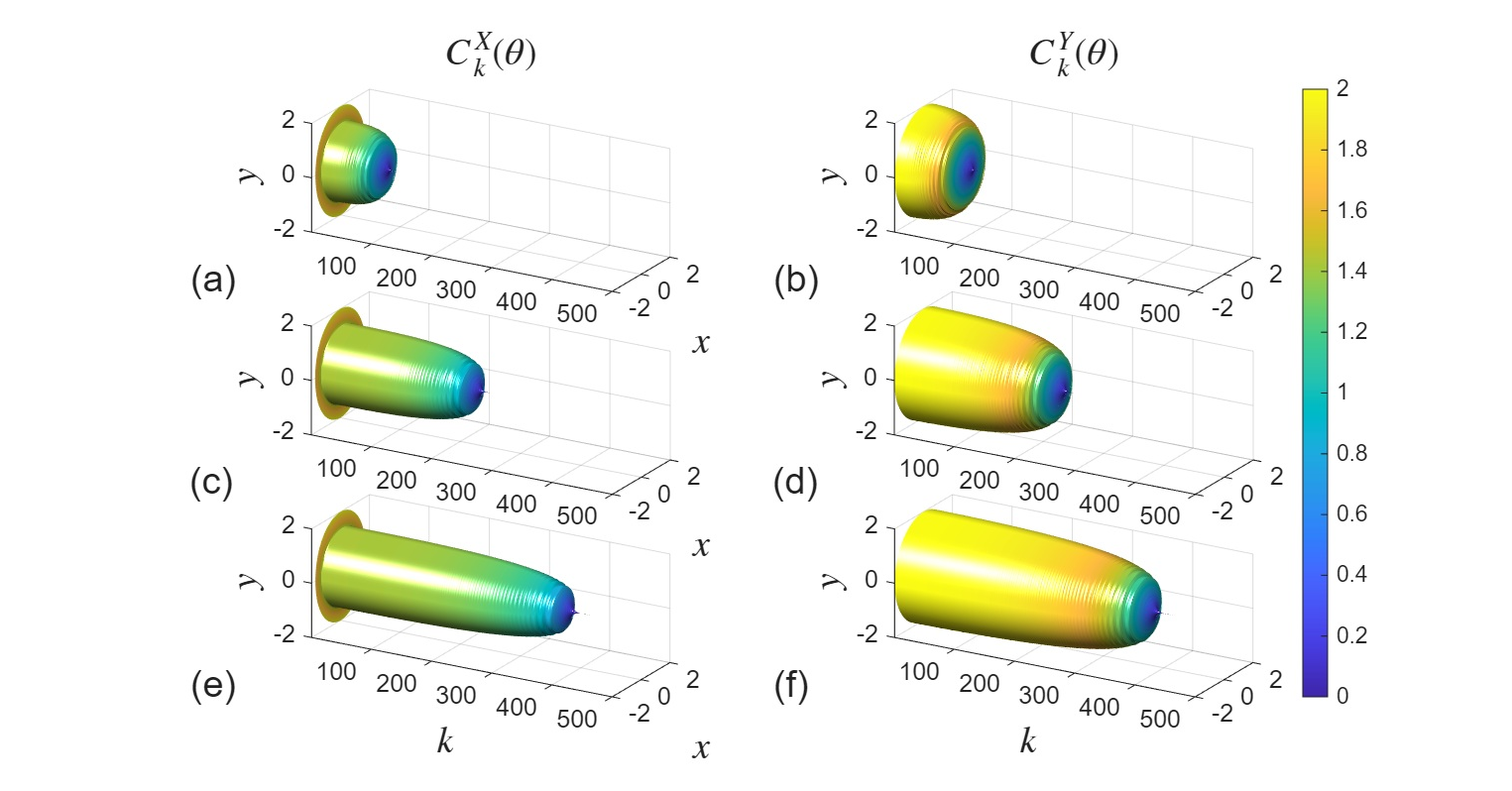}
    \caption{Snapshots of the time evolution of $C^X_k(\theta,t)$ (left column) and $C^Y_k(\theta,t)$ (right column) for an XY chain of $N_q=500$ qubits with $J' = 1.5$ and $\alpha=0.5$. 
    The top, middle, and bottom rows show $t/\tau=10,30,50$, respectively.}
    \label{fig:SnapshotsJp1p5Alpha0p5}
\end{figure}

Another helpful visualization of the propagation of the Lieb-Robinson correlation functions is shown in  \reffig{SnapshotsJp1p5Alpha0p5}.   The figure displays snapshots of  $C_k^X(\theta, t)$ and $C_k^Y(\theta,t)$ for all values of $k$ in the chain, but at three time values: $t/\tau=$10, 30, and 50. This lets us see the behavior far away from the chain's ends. The correlation front moves down the chain with the velocity given by \refeq{maximum-speed}, the speed of the fastest quasiparticle. 

At the correlation front, there is still a helical twist (hard to see at the scale shown) as the correlation with each qubit ``turns on'' in the same way as in \reffig{XYAngular}(c,f) and \reffig{CXYofT_Jp1p5_Nq50_Tf1_alpha0p5_k135}(e,f) when the front reaches it.  Behind the front's leading edge, correlations saturate to a value which is independent of $\theta$.  The nonzero anisotropy results in a saturation value for the correlation function of 2 (the maximum possible) for $C^Y$, but only approximately 1.42 for $C^X$.  Angular dependence of the correlation function persists at the left edge. It will be the task of Section \ref{sec:CorrelationSat} to understand the saturation value of these correlation functions.

\begin{figure}[htb]
    \centering
    \includegraphics[width=\columnwidth]{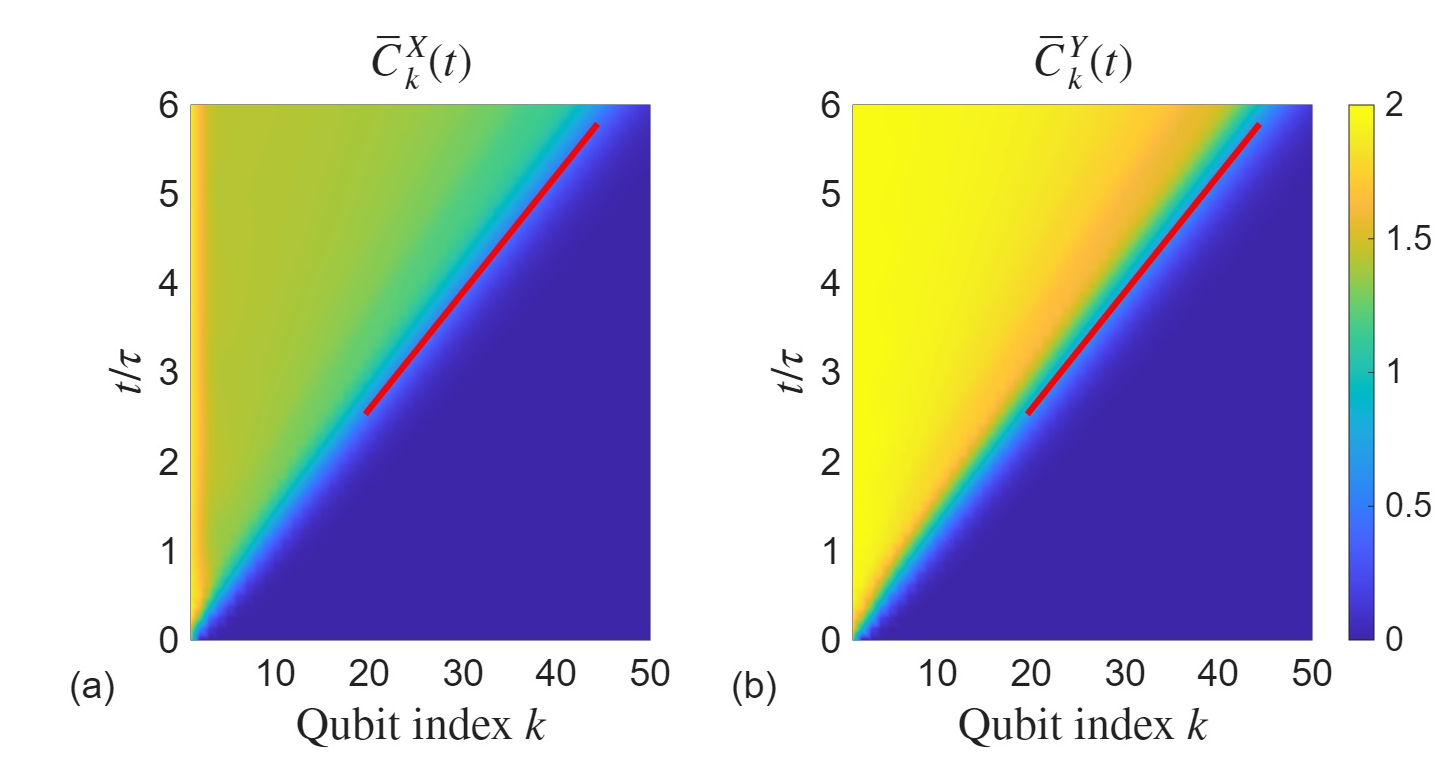}
    \caption{Light-cones for the angle-averaged correlation functions (a) $\bar{C}^X$, and (b) $\bar{C}^Y$. Results are shown for the first 50 qubits of a  500-qubit XY chain  with $J' = 1.5$ and $\alpha=0.5$. The red line segments correspond to the front velocity given by Eqs. (\ref{eq:group-velocity}) and (\ref{eq:maximum-speed}). The brighter area near the left edge of (a) is explained in \refsec{CorrelationSat} by the presence of a Majorana zero mode.
    }
    \label{fig:FigureLightConeXY_Jp1p5_Nq500_Tf6_alpha0p5}
\end{figure}

To connect this description with the usual light-cone diagram we average over the angle $\theta$ at each qubit $k$,
\begin{equation}
    \bar{C}^S_k(t) =\frac{1}{2\pi}\int_0^{2\pi} C^S_k(\theta,t) d\theta \qquad S=X,Y .
    \label{eq:Cbar}
\end{equation}
This removes information about the helical nature of the time evolution, but yields a helpful additional visualization. Figure \ref{fig:FigureLightConeXY_Jp1p5_Nq500_Tf6_alpha0p5} shows light-cones for both $\bar{C}^X_k(t)$ and $\bar{C}^Y_k(t)$. The calculation has 500 qubits but only the first 50 are shown. The color represents the value of the correlation function. 
The superimposed red line segments correspond to a front moving at the speed of the fastest quasiparticle group velocity, as given by  Eqs. (\ref{eq:group-velocity}) and (\ref{eq:maximum-speed}). The saturation value within the light-cone is noticeably lower for $\bar{C}^X$ than for $\bar{C}^Y$, as was already evident in \reffig{SnapshotsJp1p5Alpha0p5}. The brighter area along the left edge in \reffig{FigureLightConeXY_Jp1p5_Nq500_Tf6_alpha0p5}(a), corresponding to the first few qubits, represents the persistently larger correlation  for those qubits seen in \reffig{SnapshotsJp1p5Alpha0p5}(a,c,e). A detailed explanation of this is part of the work of Sections \ref{sec:MapToSingleParticle} -- \ref{sec:CorrelationSat}.

\subsection{Effect of coupling and anisotropy  \label{sec:CouplingAndAnisotropy}}

Many basic features of the propagation of correlations throughout the $J'> 1$ regime are similar to the base case in the previous section. The quantum correlation front moves down the qubit chain as shown in \reffig{SnapshotsJp1p5Alpha0p5} with a speed that depends on $\alpha$ and $J'$ as given by \refeq{maximum-speed}. The Ising limit with $\alpha=1$ is not qualitatively different than the base case shown in \reffig{CXYofT_Jp1p5_Nq50_Tf1_alpha0p5_k135} and \reffig{SnapshotsJp1p5Alpha0p5}. Two other parameter ranges are worth noting. 

\begin{figure}[htb]
    \centering
    \includegraphics[width=\columnwidth]{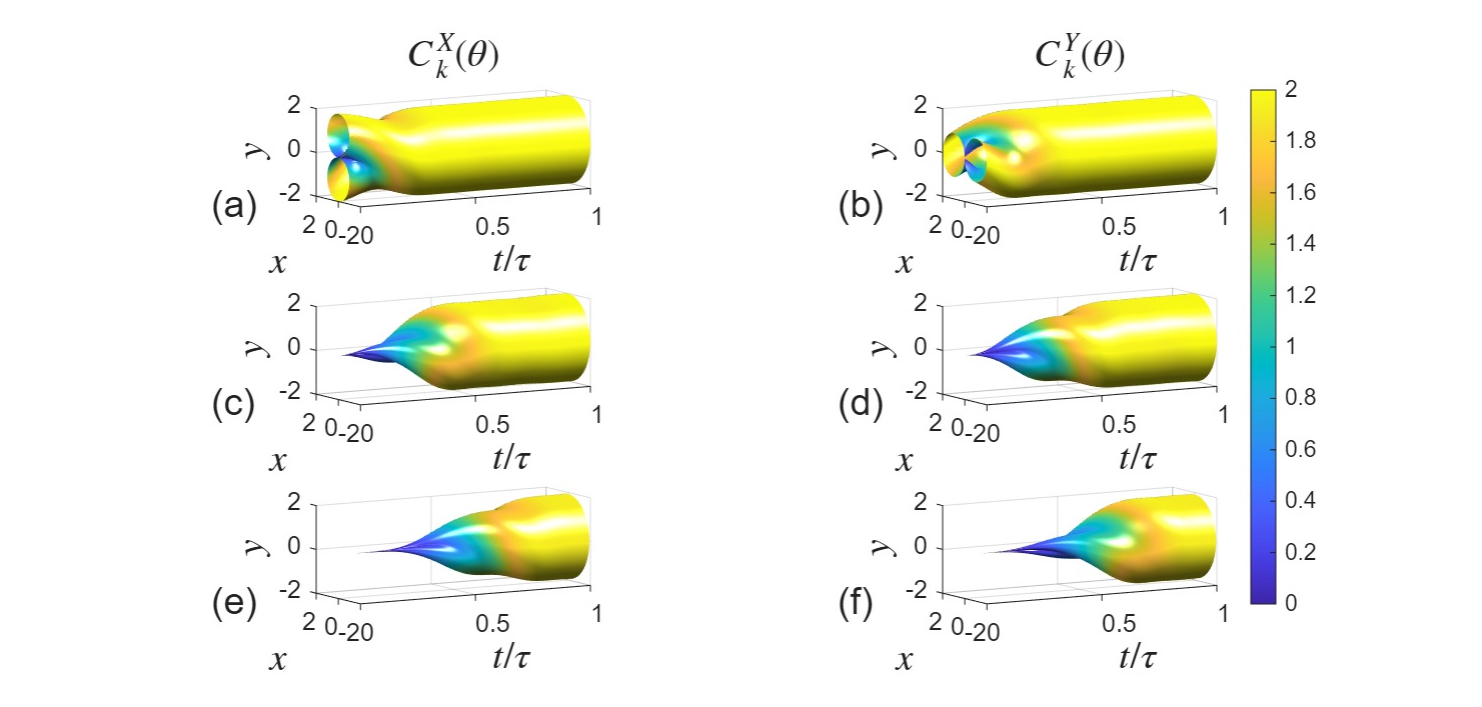}
    \caption{Isotropic XY chain. Time evolution of $C^X_k(\theta,t)$ (left column) and $C^Y_k(\theta,t)$ (right column) is shown for a chain of $N_q=500$ qubits with $J' = 1.5$ and $\alpha=0.0$. The top, middle, and bottom rows show $k=1,3,5$, respectively.
    }
    \label{fig:CXYofT_Jp1p5_Nq50_Tf1_alpha0_k135}
\end{figure}

The completely isotropic case ($\alpha=0$) is shown in \reffig{CXYofT_Jp1p5_Nq50_Tf1_alpha0_k135}.
In this case the correlation functions $C^X$ and $C^Y$ both saturate to the value of 2.

\begin{figure}[htb]
    \centering
    \includegraphics[width=\columnwidth]{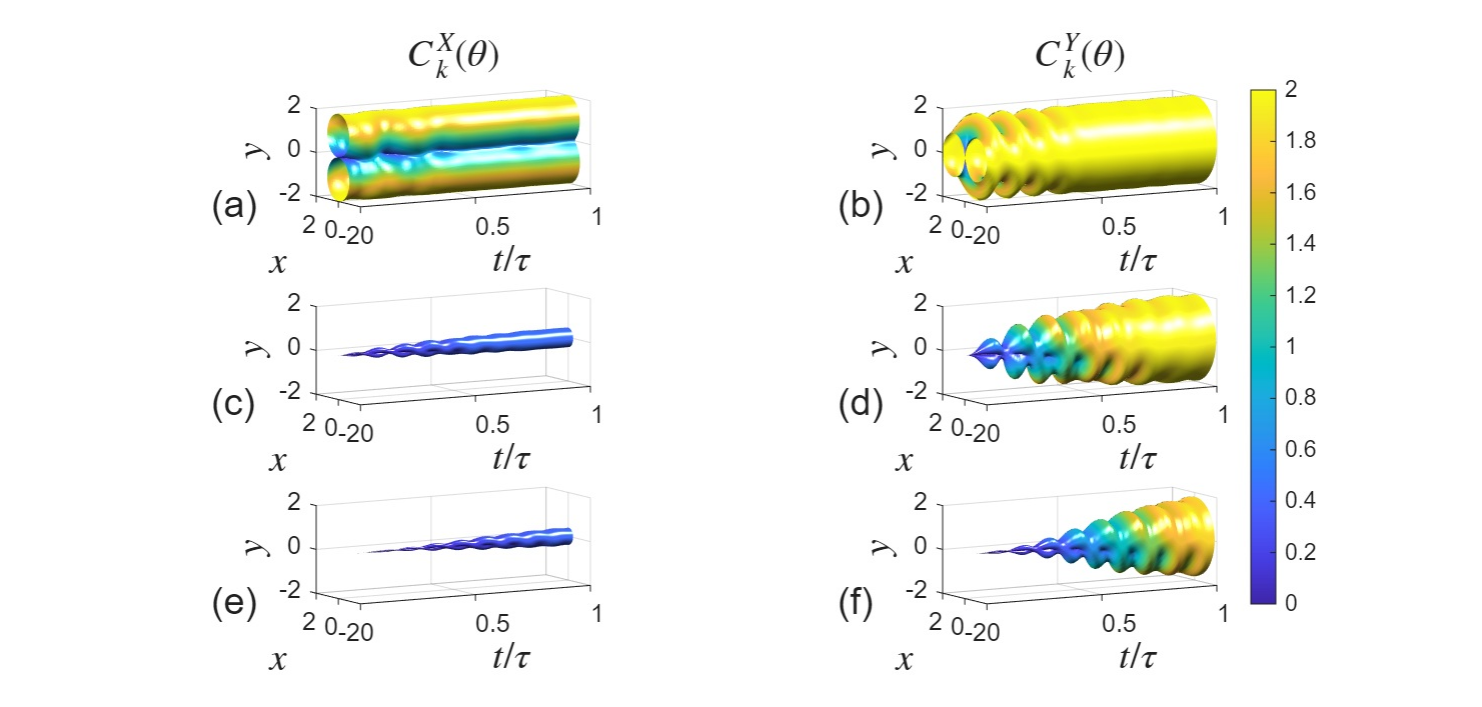}
    \caption{Strong coupling and anisotropy. Time evolution of $C^X_k(\theta,t)$ (left column) and $C^Y_k(\theta,t)$ (right column) is shown for an XY chain of $N_q=500$ qubits with $J' = 4.5$ and $\alpha=0.9$. 
        The top, middle, and bottom rows show $k=1,3,5$, respectively.}
    \label{fig:FigureCXYofT_Jp4p5_Nq50_Tf1_alpha0p9_k135}
\end{figure}

\begin{figure}[htb]
    \centering
    \includegraphics[width=\columnwidth]{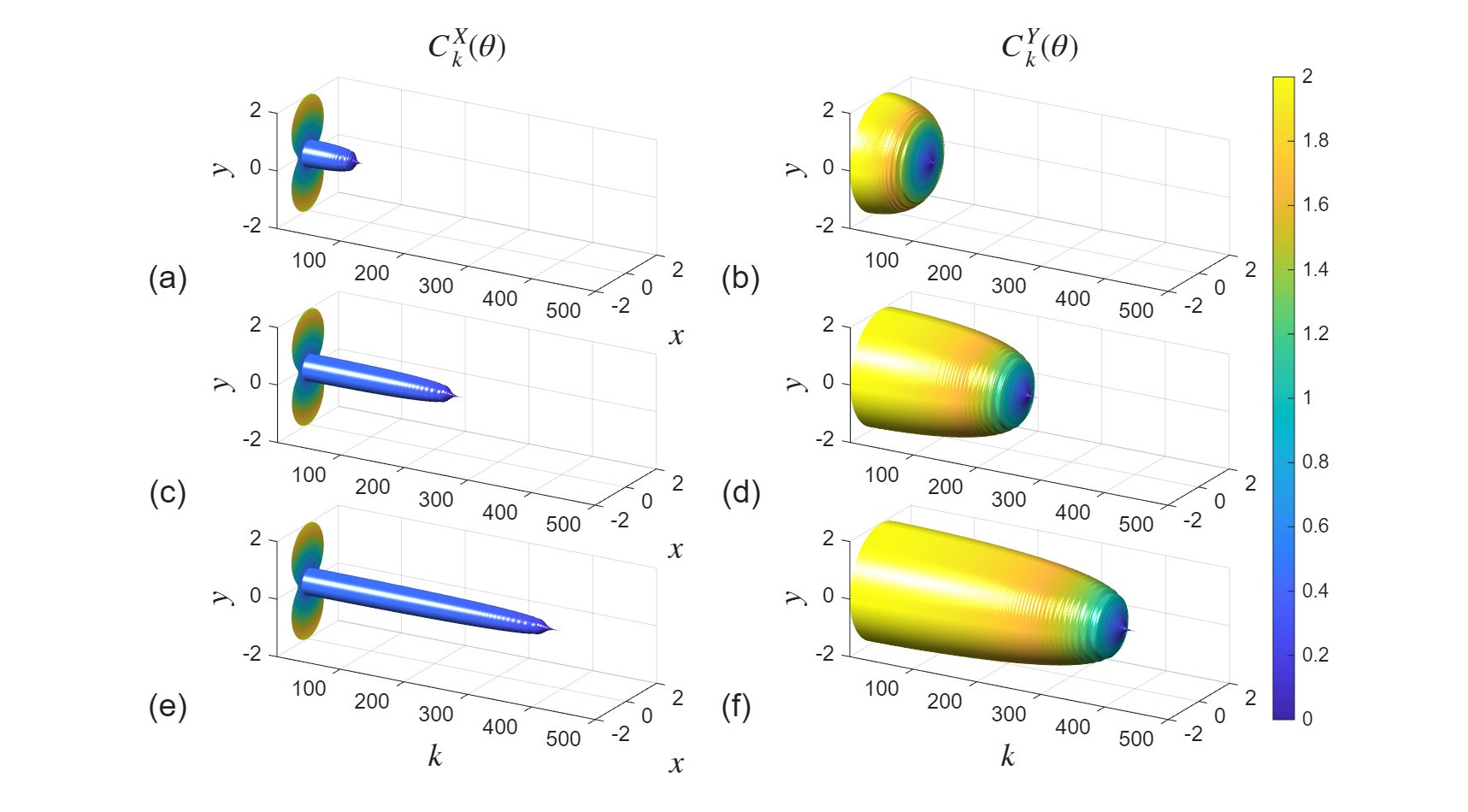}
    \caption{Strong coupling and anisotropy. Snapshots of the time evolution of $C^X_k(\theta,t)$ (left column) and $C^Y_k(\theta,t)$ (right column) for an XY chain of $N_q=500$ qubits with $J' = 4.5$ and $\alpha=0.9$. 
    The top, middle, and bottom rows show $t/\tau=10,30,50$, respectively.
    }
    \label{fig:FigureCXYtsnaps_Jp4p5_alpha0p9_103050}
\end{figure}

By contrast, results for the case of both strong coupling and strong anisotropy ($J'=4.5, \alpha=0.9$) are shown in Figures \ref{fig:FigureCXYofT_Jp4p5_Nq50_Tf1_alpha0p9_k135} and 
\ref{fig:FigureCXYtsnaps_Jp4p5_alpha0p9_103050}.
Here there is a dramatic difference in the saturation values of $C^X$ and $C^Y$. The $C^Y$ function always saturates to a value of 2, but the saturation of $C^X$ can be much less---here the value is approximately 0.456.

\subsection{Paramagnetic phase \label{sec:paramagnetic}}
\begin{figure}[htb]
    \centering
    \includegraphics[width=\columnwidth]{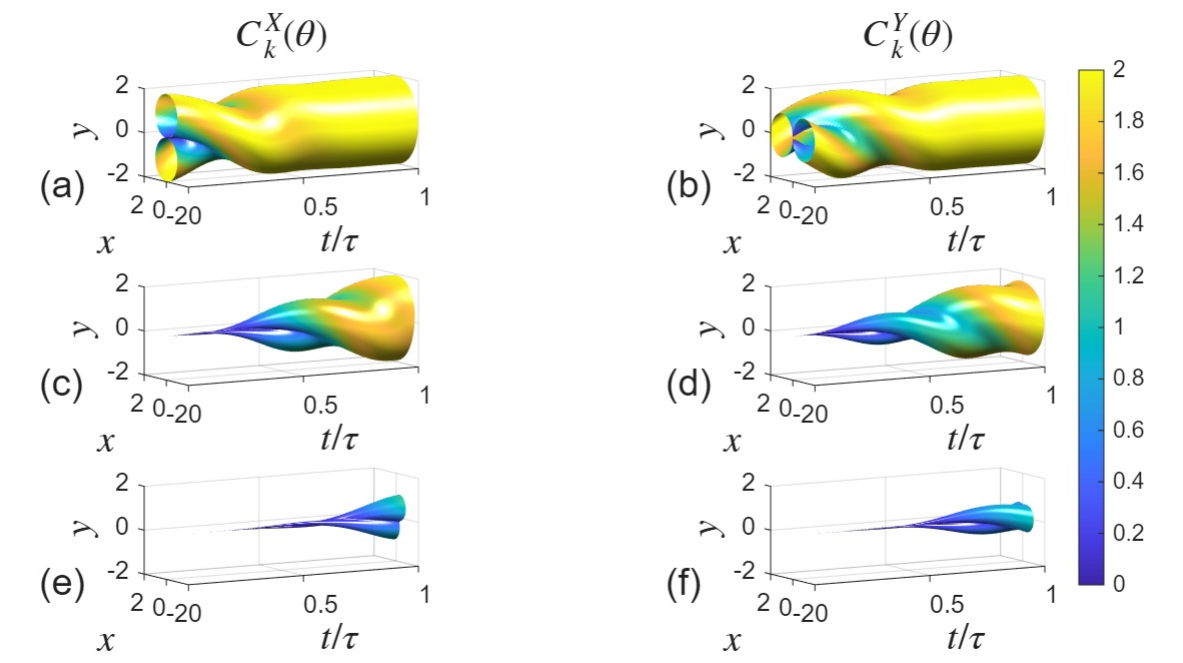}
    \caption{Paramagnetic phase. Time evolution of $C^X_k(\theta,t)$ (left column) and $C^Y_k(\theta,t)$ (right column) is displayed for an XY chain of $N_q=500$ qubits with $J' = 0.75$ and $\alpha=0.5$. 
        The top, middle, and bottom rows show $k=1,3,5$, respectively.
    }
    \label{fig:FigureCXYofT_Jp0p75_Nq50_Tf1_alpha0p5_k135}
\end{figure}

For the paramagnetic phase, both $C^X_k(\theta,t)$ and $C^Y_k(\theta,t)$ saturate to the maximum value of 2, as seen in \reffig{FigureCXYofT_Jp0p75_Nq50_Tf1_alpha0p5_k135}. The velocity of propagation down the chain is considerably reduced from the more strongly coupled case, as expected from the results shown in \reffig{XYchainVelocity}.

\subsection{Zero-field case \label{sec:ZeroField}}
\begin{figure}[htb]
    \centering
    \includegraphics[width=\columnwidth]{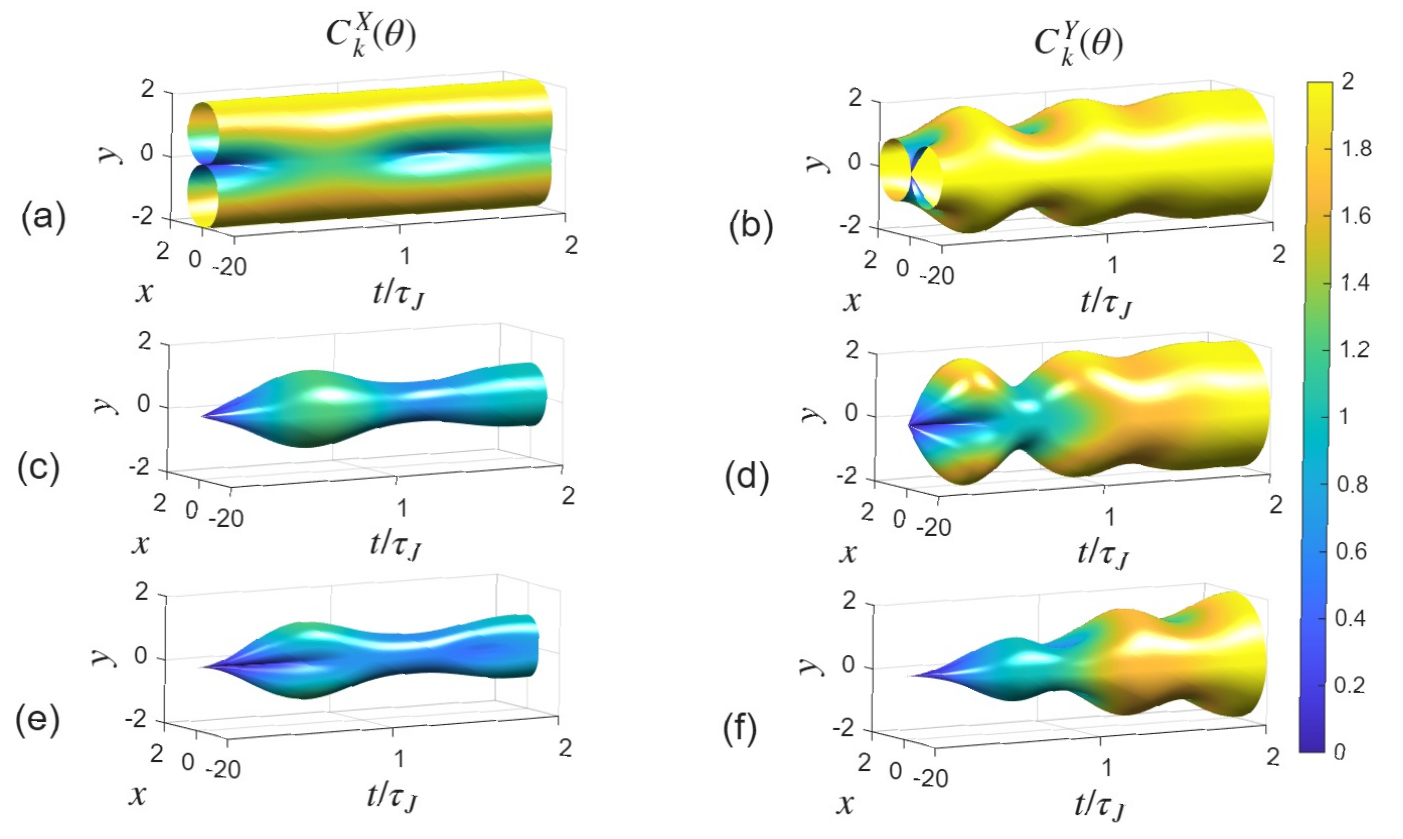}
    \caption{LR correlations in zero field.  Time evolution of $C^X_k(\theta,t)$ (left column) and $C^Y_k(\theta,t)$ (right column) is displayed for an XY chain of $N_q=500$ qubits with   $h=0$ and $\alpha=0.5$. Time is shown in units of  $\tau_J\equiv\pi\hbar/J$. 
        The top, middle, and bottom rows show $k=1,2,3$, respectively.
    }
    \label{fig:CXYnoHofT_Jp1p5_Nq50_Tf2_alpha0p5}
\end{figure}

\begin{figure}[htb]
    \centering
    \includegraphics[width=\columnwidth]{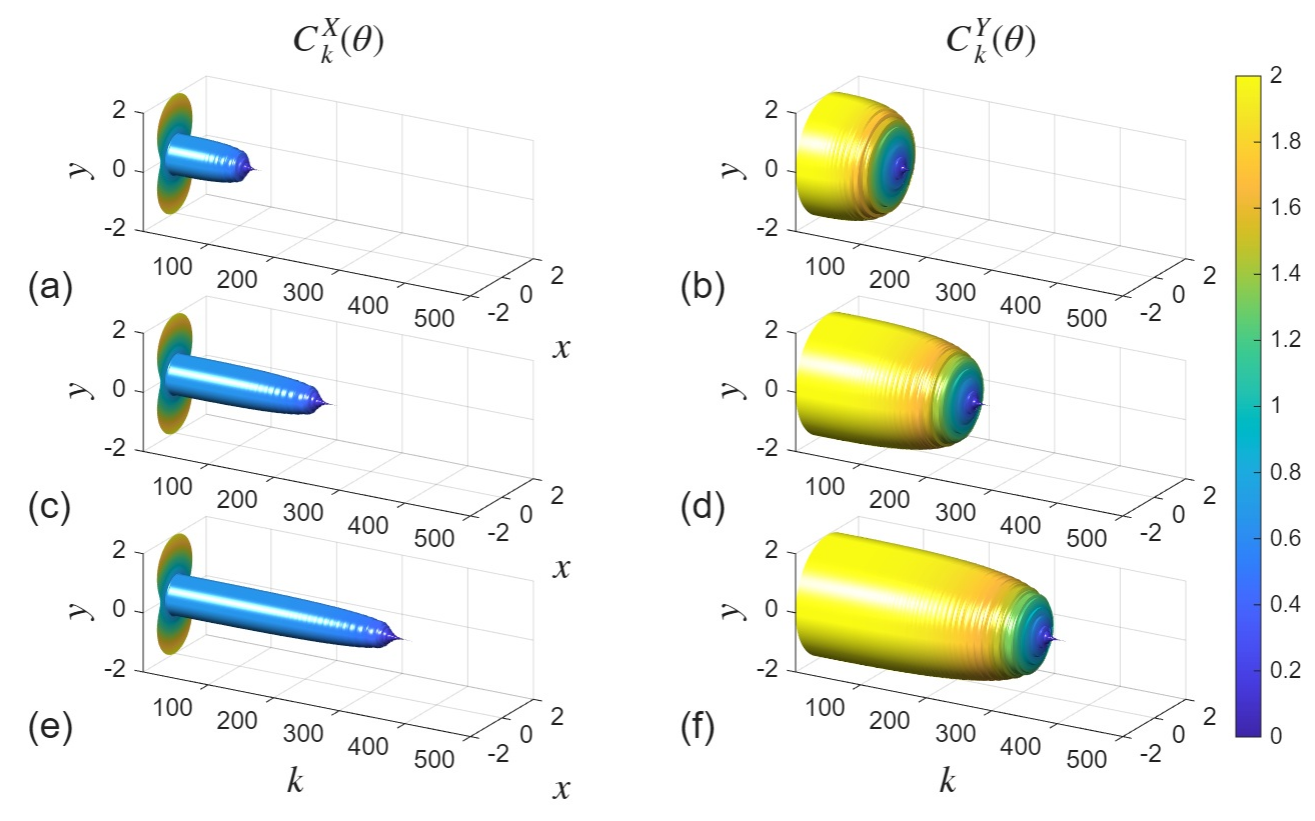}
    \caption{LR correlations in zero field.  Snapshots of  $C^X_k(\theta,t)$ (left column) and $C^Y_k(\theta,t)$ (right column) are displayed for an XY chain of $N_q=500$ qubits with  $h=0$ and $\alpha=0.5$. 
    The top, middle, and bottom rows show $t/\tau_J=35,70,105$, respectively, where $\tau_J=\pi\hbar/J$.
    }
    \label{fig:CXYnoHtsnaps_Jp1p5_alpha0p5}
\end{figure}

For the case with no transverse field  ($h=0$), $J$ is the only independent energy scale. We define the characteristic time $\tau_J\equiv \pi\hbar/J$. The Lieb-Robinson correlation functions are shown in \reffig{CXYnoHofT_Jp1p5_Nq50_Tf2_alpha0p5} and \reffig{CXYnoHtsnaps_Jp1p5_alpha0p5}. Here $\alpha=0.5$ and the snapshots  shown in \reffig{CXYnoHtsnaps_Jp1p5_alpha0p5} are for $t/\tau_J=$ 35, 70, and 105. The behavior is somewhat similar to the transverse-field case with strong coupling shown in \reffig{FigureCXYofT_Jp4p5_Nq50_Tf1_alpha0p9_k135}; however, there is no helicity to the propagation. For large $k$, \reffig{CXYnoHtsnaps_Jp1p5_alpha0p5} shows $C^Y_k(\theta,t)$ saturates to the maximum value of 2, but  $C^X_k(\theta,t)$ saturates to a value  of 2/3.

\begin{figure}[htb]
    \centering
    \includegraphics[width=\columnwidth]{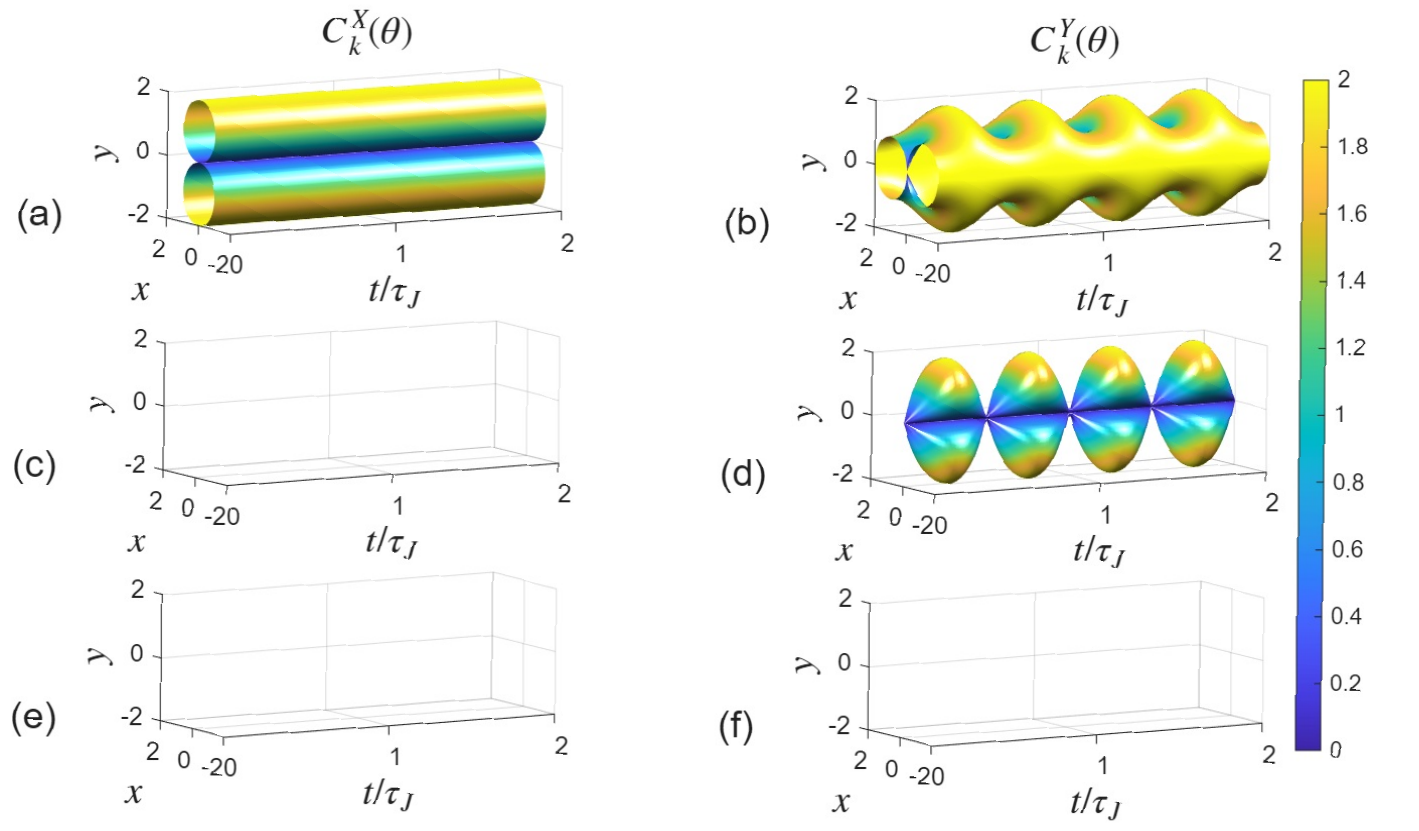}
    \caption{Zero-field Ising chain. The left and right columns show $C_k^X(\theta,t)$ and $C_k^Y(\theta,t)$ for $k=1,2,3$ from top to bottom. Time is in units of 
    $\tau_J\equiv \pi\hbar/J$.
    }
    \label{fig:FigureCXYnoHofT_Jp1p5_Nq50_Tf2_alpha1}
\end{figure}

In the zero-field Ising limit,  $\alpha=1$, the Hamiltonian in \refeq{xy_spin_hamiltonian} consists of just products of neighboring $X$ operators, e.g. $X_1 X_2$, $X_2 X_3$ etc. Because $X_1$ commutes with this Hamiltonian, it is a constant of the motion, with the result that $C^X_1(\theta,t)$ is constant in time as shown in \reffig{FigureCXYnoHofT_Jp1p5_Nq50_Tf2_alpha1}(a). The other self-correlation function, $C^Y_1(\theta,t)$ shown in \reffig{FigureCXYnoHofT_Jp1p5_Nq50_Tf2_alpha1}(b), is not time-independent. Time evolution under the zero-field Ising Hamiltonian spreads $Y_1(t)$ to include components on site $k=2$, as shown in \reffig{FigureCXYnoHofT_Jp1p5_Nq50_Tf2_alpha1}(d), but the spreading is limited to this second site. So we have $C^X_k(\theta,t)=0$ for $k>1$ and $C^Y_k(\theta,t)=0$ for $k>2$.   

\subsection{Single qubit \label{sec:SingleQubit}}
\begin{figure}[htb]
    \centering
    \includegraphics[width=\columnwidth]{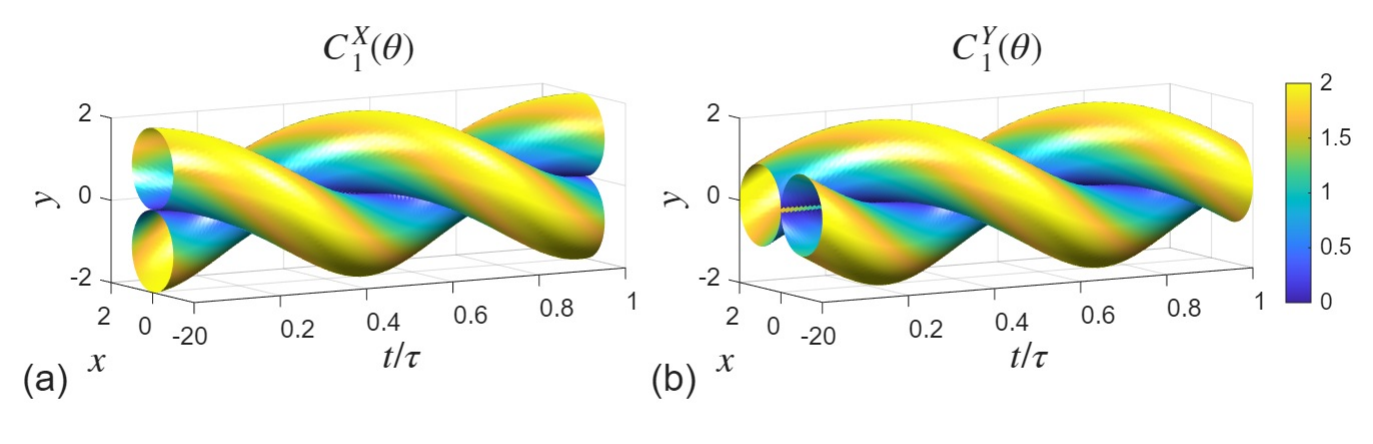}
    \caption{Time evolution of (a) $C^X_1(\theta,t)$  and (b) $C^Y_1(\theta,t)$  for an isolated single qubit. 
    }
    \label{fig:CXYofT_SingleQubit}
\end{figure}

Another limit that is illuminating is the limit of vanishing coupling between qubits ($J=0$). In that case, the chain of qubits is irrelevant and we are left with just a single qubit and its self-correlation functions. The natural time unit is again $\tau=\pi\hbar/h$. Figure \ref{fig:CXYofT_SingleQubit} shows $C^X_1(\theta)$ and $C^Y_1(\theta)$ evolving in time. Here there is naturally no saturation, just  helical motion.  This can be interpreted in terms of Larmor precession in an applied magnetic field for a spin qubit, or  as Rabi charge oscillations for a double-dot qubit. The helicity is a straightforward consequence of the equation of motion of \refeq{HeisenbergEofM} and the Pauli commutation relations.

\section{Mapping to a single-particle problem \label{sec:MapToSingleParticle}}
We map the time development of the Majorana operators in \refeq{vecGammaOfTime} to a single particle moving among $N=2N_q$ sites in a tight-binding array. Each site corresponds to a Majorana operator:
\begin{equation}
    \gamma_j \leftrightarrow \Ket{j}.
\end{equation}
We define the single-particle  state function $\Ket{\psi}$ so the probability amplitude on each site $\psi_j$ is $\braket{j|\psi}$.
We can then define the single-particle Hamiltonian matrix associated with the matrix $\mathcal{A}$, 
\begin{equation}
    \bm{H}\equiv -i\mathcal{A}.
    \label{eq:AtoH}
\end{equation}

\begin{figure}[htb]
    \centering
    \includegraphics[width=\columnwidth]{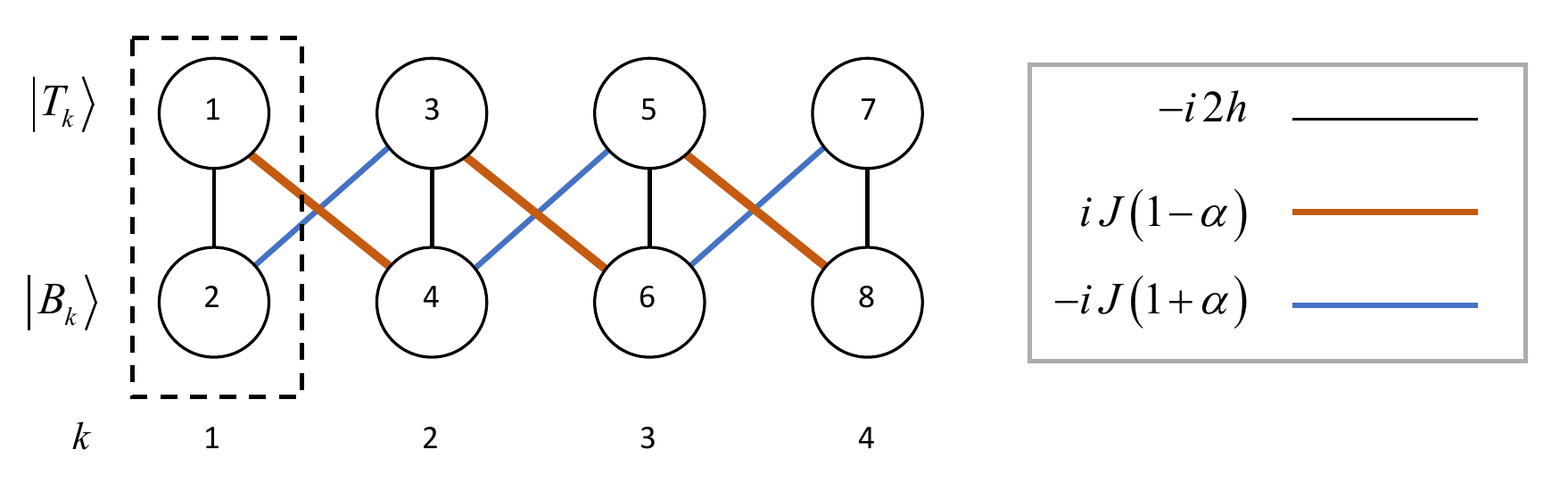}
    \caption{Generalized Creutz ladder representing the single-particle Hamiltonian in \refeq{TBHamiltonian}.
    }
    \label{fig:CreutzLadder}
\end{figure}

\noindent The matrix $\mathcal{A}$ in \refeq{AmatrixExplicit} is therefore mapped onto the single-particle Hamiltonian
\begin{align}
    \hat{H}&=  -2ih \sum_{k=1}^{N_q} \Ket{2k-1}\bra{2k} \nonumber \\
           &+iJ(1-\alpha) \sum_{k=1}^{N_q-1} \Ket{2k-1}\bra{2k+2}   \nonumber\\
           &-iJ(1+\alpha) \sum_{k=1}^{N_q-1} \Ket{2k}\bra{2k+1} + h.c.
           \label{eq:TBHamiltonian}
\end{align}
This Hamiltonian has the structure of a generalized Creutz  ladder \cite{Creutz1999, Basu2023}, as shown schematically for a four-qubit chain in \reffig{CreutzLadder}. As the figure shows, each qubit is represented in the tight-binding array by a cell of two sites (represented by a dashed box), with odd values of  $j$ on the top and even values of  $j$ on the bottom with $j\in [1,2N_q]$. It will sometimes be convenient to alternatively denote these states  using the cell index $k$ as $\Ket{T_k}\equiv \Ket{2k-1}$ for the top sites and $\Ket{B_k}\equiv \Ket{2k}$ for the bottom sites, with $k\in[1,N_q]$.

The Schr\"odinger time evolution operator for $\psi$ is then
\begin{align}
    \Ket{\psi(t)} &= e^{-i\hat{H}t/\hbar} \Ket{\psi(0)}\\
    \psi_m(t) &= \sum_{j=1}^N \left[ e^{-i\bm{H}t/\hbar}\right]_{mj} \psi_j(0)\\
              &= \sum_{j=1}^N \left[ e^{-\mathcal{A}t/\hbar}\right]_{mj} \psi_j(0)\\
              &= \sum_{j=1}^N  R_{jm}(t) \psi_j(0) \label{eq:psimRoft},
\end{align}
where we use the definition of $R$ in \refeq{Rdef}.

Consider two different initial states for the evolution of $\psi(t)$. 
Because $X_1 =\gamma_1 \leftrightarrow \Ket{1}$, we define $\psi^X$ as the state  which is  initially localized on the first site. Thus
\begin{equation}
    \psi^X_j(0)=\delta_{j,1},
    \label{eq:psiXdelta1}
\end{equation}
so \refeq{psimRoft} yields
\begin{equation}
    \psi^X_m(t)=R_{1,m}.
    \label{eq:psiXasR}
\end{equation}

Similarly because $Y_1=\gamma_2\leftrightarrow \Ket{2}$, we define $\psi^Y$ as the state  which is initially localized on the second site. Thus
\begin{equation}
    \psi^Y_j(0)=\delta_{j,2},
\end{equation}
so \refeq{psimRoft} yields
\begin{equation}
    \psi^Y_m(t)=R_{2,m}.
    \label{eq:psiYasR}
\end{equation} In either case, orthogonality of $R$ assures probability is conserved:
\begin{equation}
    \sum_{j=1}^{N} |\psi^X_j(t)|^2 =
    \sum_{j=1}^{N} |\psi^Y_j(t)|^2 =1.
\end{equation}

Equations (\ref{eq:psiXasR}) and (\ref{eq:psiYasR}) allow us to interpret the result for the correlation functions in \refeq{CXYgeneral} in terms of the single-particle wavefunctions $\psi^X$ and $\psi^Y$ (we use a superscript $S$ to represent $X$ or $Y$ for compactness):
\begin{align}
\frac{[C_k^S(\theta,t)]^2}{4}
&=
\left|\sin\theta\,\psi_{2k-1}^S(t)-\cos\theta\,\psi_{2k}^S(t)\right|^2 \nonumber\\
&+ \sum_{m=2k+1}^{N}|\psi_m^S(t)|^2, \quad S=X,Y.
\label{eq:C_probability_formula1}
\end{align}
Define a state in cell $k$ which is perpendicular to the detector direction of \refeq{VhatDef}, 
\begin{align}
\Ket{V_{k,\theta}^{\perp} }
& \equiv \sin\theta\,\Ket{T_k}-\cos\theta\,\Ket{B_k}\\
&= \sin\theta\,\Ket{2k-1}-\cos\theta\,\Ket{2k}.
\label{eq:detector_perp_state_expanded}
\end{align}

\noindent The overlap  with the time-evolved tight-binding state is
\begin{equation}
\Braket{V^{\perp}_{k,\theta} | \psi^S(t)}
= \sin\theta\,\psi_{2k-1}^S(t)
   - \cos\theta\,\psi_{2k}^S(t),
\label{eq:detector_perp_overlap}
\end{equation}
so the first term in
\refeq{C_probability_formula1} is exactly the Born
probability of the particle being found in this state.
\begin{equation}
P^S_{\perp,k}(\theta,t)
 = \left|\Braket{V^{\perp}_{k,\theta} | \psi^S(t)}\right|^2.
\label{eq:local_probability}
\end{equation}
The second term in \refeq{C_probability_formula1} is the total probability that the tight-binding
particle is found strictly to the right of cell $k$,
\begin{equation}
P^S_{>k}(t) =
\sum_{m=2k+1}^{N}
|\psi_m^S(t)|^2.
\label{eq:right_probability}
\end{equation}
Thus the Lieb-Robinson correlation function, initially defined in terms of Pauli operators on a many-body system, can be calculated from  these two single-particle probabilities,
\begin{equation}
\frac{\left[C_k^S(\theta,t)\right]^2}{4}
= P^S_{>k}(t) + P^S_{\perp,k}(\theta,t), \quad S=X,Y.
\label{eq:probability_statement_expanded}
\end{equation}
Equation (\ref{eq:probability_statement_expanded}) is the central connection between the spin problem and the tight-binding
problem. The norm of the spin commutator is directly related to ordinary one-particle probabilities.

On cell $k$, the state orthogonal to
$\ket{V^\perp_{k,\theta}}$ is
\begin{equation}
\Ket{V^{\parallel}_{k,\theta}} = \cos\theta\,\Ket{T_k}
+ \sin\theta\,\Ket{B_k}.
\label{eq:detector_parallel_state_expanded}
\end{equation}
We  define
\begin{equation}
P_{\parallel,k} \equiv \left| \cos\theta\,\psi_{2k-1}^S(t)
+ \sin\theta\,\psi_{2k}^S(t) \right|^2.
\end{equation}
The total tight-binding probability can then be separated into four mutually exclusive contributions,
\begin{equation}
1 = P_{<k} + P_{\parallel,k} + P_{\perp,k} + P_{>k},
\label{eq:ProbSumOne}
\end{equation}
where
\begin{equation}
P_{<k} \equiv \sum_{m=1}^{2k-2}|\psi_m^S(t)|^2
\end{equation}
is the probability of the particle being found strictly to the left of cell $k$.

Combining \refeq{probability_statement_expanded} and \refeq{ProbSumOne},
we obtain an equivalent complementary expression
\begin{align}
\frac{\left[C_k^S(\theta,t)\right]^2}{4}
&= 1- P_{\parallel,k} - P_{<k}
\label{eq:probability_complement_compressed}.
\end{align}
Writing this explicitly in terms of $\psi^X$ and $\psi^Y$, with time and angle dependencies included, we have
\begin{align}
\frac{\left[C_k^S(\theta,t)\right]^2}{4}
&=1 -\left| \cos\theta\,\psi_{2k-1}^S(t) + \sin\theta\,\psi_{2k}^S(t) \right|^2 \nonumber \\
&-\sum_{m=1}^{2k-2}|\psi_m^S(t)|^2, \quad S=X,Y.
\label{eq:probability_complement_expanded}
\end{align}
This form is useful  because it requires only knowing the probability amplitudes for the particle being found in or to the left of the detector cell $k$.

Consider \refeq{probability_complement_expanded} in light of the behavior one intuitively expects for the tight-binding wavefunction $\psi^X$ (we choose $X$ for specificity)  evolving under the Hamiltonian in \refeq{TBHamiltonian} for $J'>0$. 
We exclude for the moment the special case of  $h=0$ and $\alpha=1$, shown in \reffig{FigureCXYnoHofT_Jp1p5_Nq50_Tf2_alpha1}.
Figure \ref{fig:CreutzLadder} shows a short ladder of states, but let us consider a much longer ladder so that reflections from the right end of the chain are not important; we will eventually take the chain to be semi-infinite. The probability density at time $t=0$ is localized on the first site ($j=1$).  As time progresses, the probability density spreads down the chain to the right. For any cell $k$, the probability of the particle being found on or to the left of the cell would be expected to decrease  toward zero; all the probability density would eventually move far to the right of $k$. In that case, the second and third terms of \refeq{probability_complement_expanded} would go to zero and we would expect that the long-time limit of $C_k^S(\theta,t)$ would be 2. In some cases that we examined in Section \ref{sec:XYCorrelation}, the value of a correlation function saturated at 2, but for others, such as our base case shown in \reffig{SnapshotsJp1p5Alpha0p5}, it did not. 

Saturation values less than 2 can be explained if there exists a stationary zero-energy mode localized at the left edge of the chain--a Majorana zero mode (MZM). If the initial state has a nonzero projection onto this  edge mode, the corresponding probability will be trapped near the left edge. In that case the second two terms in \refeq{probability_complement_expanded} may remain nonzero and the saturation value of the correlation function can be less than 2. 

We therefore need to explore the nature of the edge zero modes and discover for which  values of the Hamiltonian parameters these MZMs exist. Calculation of the projection of these modes onto the appropriate initial states will then enable us to find the saturation values of the correlation function as a function of the parameters $J,h$ and $\alpha$.

\section{Majorana  zero modes \label{sec:MajoranaZeroModes}}

\begin{figure}[htb]
    \centering
    \includegraphics[width=\columnwidth]{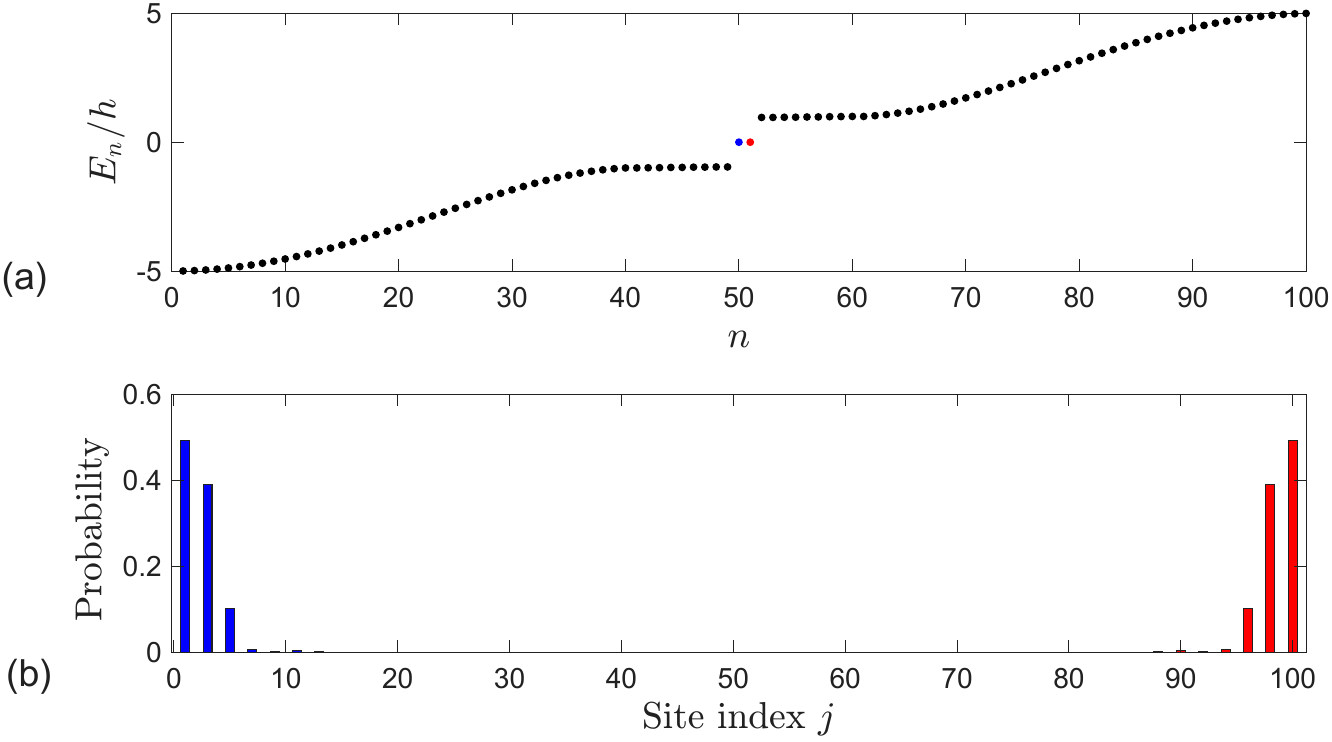}
    \caption{Majorana zero modes on the Creutz ladder. (a) Single-particle spectrum $E_n/h$ for the Hamiltonian in \refeq{TBHamiltonian} with $J'=1.5$, $\alpha=0.5$, and $N=100$ sites. Each qubit corresponds to two sites in the Creutz ladder. The blue and red dots indicate energies very near zero that correspond to the two Majorana zero modes in the long chain limit. (b) 
    Site probabilities for the left-localized (blue) and right-localized (red) combinations of these two nearly-degenerate states. 
    }
    \label{fig:FigureZeromode}
\end{figure}

\subsection{Preliminary numerical results \label{sec:NumericalMZM}}
Before deriving  analytical results for the Majorana edge zero modes, it is helpful to see them calculated numerically. Figure \ref{fig:FigureZeromode}(a) shows the energy spectrum for the Hamiltonian in \refeq{TBHamiltonian} with $J'=1.5$, $\alpha=0.5$, and $N_q=50$ qubits ($N=100$ tight-binding sites). There are two MZMs in the gap. 

Figure \ref{fig:FigureZeromode}(b) shows the site probability density for the left and right edge modes. Importantly, the left edge MZM, shown in blue,  has  nonzero probability only on odd numbered sites---that is for the top sites labeled $\ket{T_k}$ in \reffig{CreutzLadder}. The right edge MZM is nonzero only for even (bottom) sites $\ket{B_k}$. In \reffig{CreutzLadder}, it is clear that a rotation of the whole array in the plane by $\pi$ takes  top states into bottom states while preserving the arrangement of hopping strengths and so transforms one edge mode into the other. 

Strictly speaking, for a finite-length chain such as is shown here, the two edge modes are not exactly degenerate. The two end states hybridize into a pair of finite-chain eigenstates with a small energy splitting. A linear combination of these two  states forms the two end modes. The mixing between the two localized end modes is exponentially suppressed as the chain is lengthened. We will consider semi-infinite chains supporting just the left edge MZM below.

\subsection{Solving for Majorana zero modes \label{sec:SolvingMZM}}

The MZMs satisfy $H\Ket{0}=0$,
or equivalently, 
\begin{equation} 
    \sum_{j=1}^N \mathcal{A}_{i,j}\psi_j=0.
    \label{eq:ZeroEnergyEquation}
\end{equation}

\noindent As with any state on the chain, the MZM can be written
\begin{equation}
\Ket{0}
= \sum_{k=1}^{N_q}
\left( u_k\Ket{T_k} + v_k \Ket{B_k}\right).
\label{eq:generalZeroState}
\end{equation}

The matrix $\mathcal{A}$ in \refeq{AmatrixExplicit} connects odd
Majorana indices only to even Majorana indices. 
In \reffig{CreutzLadder}, this is apparent in that hopping matrix elements exist only between top dots and bottom dots. One can reorder the basis states $\Ket{j}$ so that all top sites are followed by all bottom sites and write a general zero-energy vector as
\begin{equation}
\Ket{0}
=
\begin{pmatrix}
\bm u\\
\bm v
\end{pmatrix},
\label{eq:reorderedUV}
\end{equation}
where $\bm u=(u_1,u_2,\ldots)^T$ and
$\bm v=(v_1,v_2,\ldots)^T$.

\noindent The re-ordered matrix $\tilde{\mathcal{A}}$
then has the bipartite form
\begin{equation}
\tilde{\mathcal{A}}=
\begin{pmatrix}
0    & M\\
-M^T &0
\end{pmatrix}, 
\label{eq:bipartite_A_expanded}
\end{equation}
where the $N_q\times N_q$ matrix $M$ is
\begin{widetext}
\begin{equation}
M=\begin{pmatrix}
2h & -J(1-\alpha) & 0 & \cdots & 0 \\
-J(1+\alpha) & 2h & -J(1-\alpha) & \ddots & \vdots \\
0 & -J(1+\alpha) & 2h & \ddots & 0 \\
\vdots & \ddots & \ddots & \ddots & -J(1-\alpha) \\
0 & \cdots & 0 & -J(1+\alpha) & 2h
\end{pmatrix}
\label{eq:Mmatrix}.
\end{equation}
\end{widetext}

Substitution of \refeq{reorderedUV} into
\refeq{ZeroEnergyEquation}  then gives us
\begin{equation}
M\bm{v}=0, \qquad  M^T\bm{u}=0.
\label{eq:zero_sublattice_equations}
\end{equation}
The amplitudes for the MZMs occupying the  top and bottom sites thus are solutions of different equations and can be considered separately.  

\subsection{Semi-infinite chain \label{sec:SemiInfiniteChain}}

We now consider  a semi-infinite chain with cell indices $k=1,2,3, \ldots$ and with parameters
\begin{equation}
0 < \alpha \le 1, \qquad J'=J/h >0.
\label{eq:parameterRegime1}
\end{equation}

\noindent The $h=0$ regime will be treated in Section \ref{sec:SatZeroField}. We are looking for a localized left-edge MZM. A localized state must be normalizable, so its amplitudes must satisfy
\begin{equation}
\sum_{k=1}^{\infty}
\left(|u_k|^2+|v_k|^2\right)<\infty.
\label{eq:zero_normalizability}
\end{equation}

\subsubsection{Bottom sublattice \label{sec:BottomSublattice}}

First consider a possible MZM edge state supported on the bottom sublattice, so that
$u_k=0$. Equations~(\ref{eq:Mmatrix}) and
(\ref{eq:zero_sublattice_equations}) give the second-order recurrence relation
\begin{align}
&J'(1-\alpha)v_{k+1}-2v_k+J'(1+\alpha)v_{k-1}=0\nonumber\\
\quad
&\qquad\text{where }v_0\equiv0.
\label{eq:bottom_recurrence}
\end{align}
For $0 < \alpha <1$, we look for solutions of the form  $v_k=\mu^k$. Here $\mu=v_{k+1}/v_k$ is the characteristic ratio between successive amplitudes ($k\ge 1$) and the superscript represents  exponentiation. Substitution into \refeq{bottom_recurrence} then yields
\begin{equation}
J'(1-\alpha)\mu^2-2\mu+J'(1+\alpha)=0.
\label{eq:bottom_characteristic}
\end{equation}
We denote the two roots of \refeq{bottom_characteristic} by
$\mu_+$ and $\mu_-$.

For the quadratic equation $ax^2+bx+c=0$, Vieta's formulas for the roots $z_1$ and $z_2$ are  $z_1  + z_2=-b/a$ and $z_1 z_2=c/a$.
Applying the latter to \refeq{bottom_characteristic} tells us that
\begin{equation}
\mu_+ \mu_-=\frac{1+\alpha}{1-\alpha}>1.
\label{eq:bottom_root_product}
\end{equation}

For nonidentical roots, the general solution of \refeq{bottom_recurrence} is the linear combination  $v_k=c^+ \mu_+^k + c^-\mu_-^k$. The boundary condition $v_0=0$ requires $c^+ = -c^-$ so
\begin{equation}
v_k=c (\mu_+^k - \mu_-^k).
\label{eq:vjCpCm}
\end{equation}

\noindent By  \refeq{bottom_root_product} $|\mu_+\mu_-|>1$, so at least one root must have magnitude greater than one, resulting in  exponentially increasing $v_k$ values, which  violates the normalization condition.

If the roots are identical, the general solution is $v_k=(a+bk)\mu^k$. With the boundary condition, this results in the solution $v_k=bk\mu^k$. Since \refeq{bottom_root_product} implies $|\mu|>1$, the solution cannot be normalized.

At $\alpha=1$, \refeq{bottom_recurrence} evaluated for $k=1$ gives $v_1=0$ and then $v_k=0$ recursively. 

Thus no  normalizable left-edge MZM is
supported on the bottom sublattice.

\subsubsection{Top sublattice \label{sec:TopSublattice}}
We consider a possible edge mode on the top sublattice so 
\begin{equation}
    \Ket{0}=\sqrt{w}\sum_{k=1}^\infty u'_k \Ket{T_k},
\end{equation}
where $w$ is an overall normalization factor and we can take $u'_1=1$. 
Equations (\ref{eq:nonZeroA}) and 
(\ref{eq:zero_sublattice_equations}) 
give the top-sublattice recurrence
\begin{equation}
J'(1+\alpha)u'_{k+1}-2u'_k+J'(1-\alpha)u'_{k-1}=0,
\quad  u'_0=0.
\label{eq:top_recurrence_expanded}
\end{equation}
The condition $u'_0=0$ represents the open left boundary. 

To solve \refeq{top_recurrence_expanded}, we seek solutions of the form
$u'_k=\lambda^k$. The characteristic equation is then
\begin{equation}
P(\lambda)=J'(1+\alpha)\lambda^2-2\lambda+J'(1-\alpha)=0.
\label{eq:characteristic_expanded}
\end{equation}
Define
\begin{equation}
\omega\equiv\sqrt{1-J^{'2} (1-\alpha^2)}.
\label{eq:omega_definition_expanded}
\end{equation}
The two roots of \refeq{characteristic_expanded} are
\begin{equation}
\lambda_\pm=\frac{1\pm\omega}{J'(1+\alpha)}.
\label{eq:lambda_roots_expanded}
\end{equation}
For distinct roots, applying $u'_0=0$ and $u'_1=1$ gives
\begin{equation}
u'_k=\frac{\lambda_+^k-\lambda_-^k}{\lambda_+-\lambda_-}.
\label{eq:zero_profile_expanded}
\end{equation}
For  $\omega\ne 0$,  substituting \refeq{lambda_roots_expanded} gives
\begin{equation}
u'_k = \frac{(1+\omega)^k-(1-\omega)^k}
{2\omega\,[J'(1+\alpha)]^{k-1}}.
\label{eq:zero_profile_omega_expanded}
\end{equation}
The case of $\omega=0$ is considered below.

We examine the roots of $P(\lambda)$. From Vieta's formulas we have
\begin{align}
s &\equiv \lambda_++\lambda_-
= \frac{2}{J'(1+\alpha)}\label{eq:rootsum}\\
r &\equiv \lambda_+\lambda_- =
\frac{1-\alpha}{1+\alpha}\label{eq:rootproduct}.
\end{align}
For \(0<\alpha\leq1\), therefore,
\begin{equation}
0\leq r<1.
\label{eq:r_range_expanded}
\end{equation}

\noindent From \refeq{omega_definition_expanded}  and \refeq{lambda_roots_expanded}, we can see that if 
\begin{equation}
{J'}^2 (1-\alpha^2)>1,
\label{eq:complexRootCondition}
\end{equation}
then the roots are complex conjugates and
\begin{equation}
|\lambda_+|^2 = |\lambda_-|^2 = \lambda_+\lambda_- 
= r<1,
\end{equation}
so both terms in \refeq{zero_profile_expanded} decay in magnitude, permitting the existence of a normalizable state.

The case when the roots are real requires more attention. For $0<\alpha<1$, the  product of the roots given by  \refeq{rootproduct} is positive, so both roots must be negative or both must be positive. Since their sum given by \refeq{rootsum} is positive, we can conclude that both roots are nonnegative. (For the Ising $\alpha=1$ case, the roots are 0 and $1/J'$.) Now we evaluate $P(\lambda=1)$ using  \refeq{characteristic_expanded} expressed in product form.
\begin{equation}
    P(1)=J'(1+\alpha) (1-\lambda_+)(1-\lambda_-).
\end{equation}
Using \refeq{rootsum} and \refeq{rootproduct} this can be written 
\begin{equation}
     (1-\lambda_+)(1-\lambda_-) =\frac{2(J'-1)}{J'(1+\alpha)}.
     \label{eq:oneFromRootProduct}
\end{equation}
We can use \refeq{oneFromRootProduct} to classify the normalizability of $u'_k$.

If $J'<1$, the RHS of \refeq{oneFromRootProduct} is negative, so one factor on the LHS must be negative and the other positive. Therefore, at least one root is greater than 1, so the values of  $u'_k$ will not support a normalizable state. No edge MZM then exists.

If $J'=1$,  the RHS of \refeq{oneFromRootProduct} is 0, so at least one root is 1. No edge state can then exist.

If  $J'>1$,  the RHS of \refeq{oneFromRootProduct} is positive, so either both factors on the LHS are positive or both are negative. If both factors were negative, that would imply both roots are greater than 1, but then their product would be greater than 1, contradicting \refeq{r_range_expanded}. It follows that both factors must be positive and therefore both roots must be less than 1, supporting a normalizable edge state.

Therefore the requirement for a normalizable MZM is 
\begin{equation}
J'>1 \quad \text{and} \qquad   0<\alpha\le 1
\end{equation}
The condition in \refeq{complexRootCondition} is subsumed under this condition. Normalization then requires
\begin{equation}
    1=w\sum_{k=1}^\infty |u'_k|^2. 
\end{equation}
Using \refeq{zero_profile_omega_expanded},  one obtains
\begin{equation}
\sum_{k=1}^{\infty} |u'_k|^2 
= \frac{{J'}^2(1+\alpha)^2}
        {4\alpha ({J'}^2-1)},
\qquad J'>1.
\label{eq:sum_closed_expanded}
\end{equation}
So the normalization factor is
\begin{align}
w =
\frac{4\alpha}{(1+\alpha)^2}
\left(1-\frac{1}{{J'}^2}\right).
\label{eq:w_expanded}
\end{align}

\noindent Because $u'_1=1$, $w$ is also the probability of the MZM on
the first top site $T_1$.

The probability distribution of the MZM $p^0_k$ is  then
\begin{equation}
p_k^0\equiv w|{u'}_k|^2
=
\alpha({J'}^2-1)
\left|
\frac{(1+\omega)^k-(1-\omega)^k}
{\omega[J'(1+\alpha)]^k}
\right|^2,
\label{eq:closed_expanded}
\end{equation}
where $\omega$ is given by \refeq{omega_definition_expanded}. Since the edge mode is localized,
\begin{equation}
\sum_{k=1}^{\infty}p_k^0=1, \text{  and}\quad
\lim_{k\rightarrow\infty} p_k^0 = 0.
\label{eq:p_zero_expanded}
\end{equation}

When $\omega=0$, the roots coincide and the continuous limit of
\refeq{zero_profile_omega_expanded} is
\begin{align}
u'_k&=k \lambda^{k-1}, \quad \lambda= \frac{1}{J'(1+\alpha)}\\
p^0_k&=wk^2 \lambda^{2(k-1)}
\label{zero_profile_repeated_root_expanded}
\end{align} 
The normalization  and expression for $w$ in \refeq{w_expanded} remain valid.

\subsubsection{Isotropic case \label{sec:IsotropicMZM}}
When $\alpha=0$, both top and bottom sublattices obey the same recurrence relationship with characteristic equation, 
\begin{align}
    P(\lambda)=J'\lambda^2 -2\lambda +J'=0\nonumber\\
    \lambda_{\pm}=\frac{1\pm \sqrt{1-{J'}^2}}{J'}.
\end{align}
For distinct roots the general solution is $u_k=c^+\lambda_+^k + c^-\lambda_-^k$. The condition $u_0=0$ requires $c^+ =-c^-$.

For $0<J' < 1$, the roots are real and positive, and by \refeq{rootproduct}, the roots are reciprocal.  So at least one must be greater than 1, resulting in a non-normalizable solution. 

If $J'=1$, the roots are both equal to 1. The solution with $u_1=1$ is then $u_k=k$, which is not normalizable. 

If $J'>1$, the roots are complex conjugates and  \refeq{rootproduct} implies they have unit modulus, again resulting in a non-normalizable solution. 

We conclude that  neither sublattice can support an MZM in the isotropic case.

\section{LR Correlation saturation values \label{sec:CorrelationSat}}
Our goal here is to use the calculation of the Majorana zero modes in the previous section together with the single-particle model of Section \ref{sec:MapToSingleParticle} to explain the observed saturation of the calculated correlation functions in time as seen in Figures \ref{fig:CXYofT_Jp1p5_Nq50_Tf1_alpha0p5_k135} --\ref{fig:FigureCXYnoHofT_Jp1p5_Nq50_Tf2_alpha1}.

We define  saturation values of the Lieb-Robinson correlation functions for the long-time limit of $C^X$  and $C^Y$, if such a limit exists.    
\begin{align}
    C^X_{k,\text{sat}}(\theta) \equiv \lim_{t\rightarrow\infty} 
    C^X_k(\theta,t)\\
    C^Y_{k,\text{sat}}(\theta) \equiv \lim_{t\rightarrow\infty} 
    C^Y_k(\theta,t)
\label{eq:CXYTlimit}        
\end{align}
For each qubit $k$, these are the values of the correlation functions long after the correlation front has passed by. See, for example, \reffig{FigureCXYofT_Jp4p5_Nq50_Tf1_alpha0p9_k135}. We are assuming a semi-infinite chain, though the results for long finite chains that we have seen in Section \ref{sec:XYCorrelation}  well approximate the saturation values for times such that the correlation front is far from both left and right edges. 

After taking the long-time limit at fixed $k$, we take $k\to\infty$ to obtain the bulk saturation values. 
\begin{align}
    C^X_{\text{sat}}(\theta) &\equiv \lim_{k\to\infty} 
    C^X_{k,\text{sat}}(\theta)\\
    C^Y_{\text{sat}}(\theta) &\equiv \lim_{k\to\infty} 
    C^Y_{k,\text{sat}}(\theta).
\label{eq:CXYlimit}        
\end{align}
See, for example, \reffig{FigureCXYtsnaps_Jp4p5_alpha0p9_103050}. 

For the paramagnetic phase ($0<J'<1$) there is no MZM supported, so on the basis of  the previous analysis we conclude that both $C^X_{k,\text{sat}}(\theta)$ and  $C^Y_{k,\text{sat}}(\theta)$ saturate at a value of 2 as therefore do $C^X_{\text{sat}}$ and $C^Y_{\text{sat}}$.  This agrees with the results shown in Section \ref{sec:paramagnetic}.

\subsection{Saturation values of $C^X$ \label{sec:CorrSatCX}}

Recall that for the $X_1$ initial state we calculate $C^X_k(\theta,t)$ using the tight-binding mapping in Section \ref{sec:MapToSingleParticle}.  We solve for $\psi_k(t)$ using a state which is initially localized on site $\Ket{1}=\Ket{T_1}$, as in \refeq{psiXdelta1}. If there were  no overlap between this initial state and the stationary MZM, then the probability density would be transported away from the left boundary and into the bulk; the amplitude $\psi_k$ at every fixed site $k$  would decay in time. Equation (\ref{eq:probability_complement_expanded}) would then yield a saturation value of 2. We can now calculate this overlap,
\begin{equation}
    \Braket{0|T_1}=\sqrt{w},
\end{equation}
where $w$ is given by \refeq{w_expanded}. A fraction $w$ of the initial tight-binding probability is trapped in the stationary MZM. The quantity $p^0_k$ is the  MZM probability on site $\Ket{T_k}$. The actual stationary probability produced by the $X_1$ initial state is therefore $w p^0_k$.

The cumulative zero-mode probability strictly to the left of cell $k$ is
\begin{equation}
    P^{X,0}_{<k} = \sum_{m=1}^{k-1}   p^0_m.
\end{equation}
The saturation (long-time) limit of \refeq{probability_complement_expanded} therefore becomes
\begin{align}
\frac{[C_{k,\mathrm{sat}}^X(\theta)]^2}{4}
= 1- w \left[ p_k^0\cos^2\theta  + P^{X,0}_{<k}\right], \nonumber\\
\qquad  \text{for } 0<\alpha\le1, \quad J'>1.
\label{eq:x_sat_expanded}
\end{align}
Note that the $\psi_{2k}$ term in \refeq{probability_complement_expanded} is zero because there is no MZM probability on the bottom sites.

Equation (\ref{eq:x_sat_expanded}) applies in the long-time limit for any qubit $k$. If $k>>1$, however, the expression simplifies further because the MZM probability $p^0_k \rightarrow 0$ for large $k$.  The cumulative zero-mode probability then encompasses the entire state so $P^{X,0}_{<k} \rightarrow 1$. The result is 
\begin{align}
    C^X_{\text{sat}}&= 2 \sqrt{1-w} \nonumber \\
    &= 2\sqrt{1- \frac{4\alpha}{(1+\alpha)^2}
\left(1-\frac{1}{{J'}^2}\right)}\nonumber\\ 
   & \qquad\text{for } k>>1, \quad 0<\alpha \le 1, \quad J'>1.
   \label{eq:CXsat}
\end{align}

For the Ising limit of $\alpha=1$, \refeq{CXsat} yields $C^X_{\text{sat}}=2/J'$ for $J'\ge1$, in agreement with the numerical results of \cite{Lent2024}, which had hitherto been observed but not explained. 

\subsection{Saturation values of $C^Y$ \label{sec:CorrSatCY}}
For the $Y_1$ initial state,
$|\psi^Y(0)\rangle=|B_1\rangle$. The MZM has no bottom-sublattice
amplitude, so
\begin{equation}
\langle0|B_1\rangle=0.
\label{eq:y_zero_overlap}
\end{equation}
There is therefore no stationary boundary contribution from the MZM,
and the saturation limit of \refeq{probability_complement_expanded} for $S=Y$ becomes
\begin{equation}
C_{k,\mathrm{sat}}^Y(\theta) = C^Y_{\text{sat}}=2.
\label{eq:y_sat_expanded}
\end{equation}

\section{LR Saturation in zero field \label{sec:SatZeroField}}
The previous results assumed $h>0$ and so used the ratio $J'=J/h$ to characterize the XY chain. Here we redo the analysis for the zero field case, finding the Majorana zero modes and calculating the saturation values of the correlation functions using the mapping onto the single-particle problem. 

Setting $h=0$ in \refeq{nonZeroA} gives the non-zero upper diagonal matrix elements
\begin{align}
\mathcal{A}_{2j,2j+1} &= J(1+\alpha)\nonumber \\
\mathcal{A}_{2j-1,2j+2} &= -J(1-\alpha).
\end{align}
The corresponding tight-binding graph (see \reffig{CreutzLadder}) separates into two disconnected chains, one beginning at $\Ket{T_1}$ and the other beginning at $\Ket{B_1}$:
\begin{align}
&T_1\leftrightarrow B_2\leftrightarrow T_3\leftrightarrow B_4\leftrightarrow\cdots 
\label{eq:T1Sequence}\\
&B_1\leftrightarrow T_2\leftrightarrow B_3\leftrightarrow T_4\leftrightarrow\cdots
\label{eq:B1Sequence}.
\end{align}
The hopping magnitudes alternate between $J(1-\alpha)$ and $J(1+\alpha)$,
with the order reversed on the two chains.

\subsection{Zero-field saturation values of $C^X$ \label{sec:SatZeroFieldCX}}
To find the saturation behavior of $C^X$, we look for an MZM corresponding to the chain (\ref{eq:T1Sequence}) which begins at $\Ket{T_1}$ and has the form
\begin{align}
\Ket{0_{\text{X}}}
&= \sum_{n=1}^{\infty}
\left[   r_n  \Ket{T_{2n-1}} + s_n \Ket{B_{2n}} \right],
\end{align}
or, in terms of the  single-particle basis $\{\Ket{j}\}$,  
\begin{align}
\Ket{0_{\text{X}}}&=  \sum_{n=1}^{\infty}
\left[   r_n  \Ket{4n-3} + s_n \Ket{4n} \right].
\label{eq:no_field_zero_general_X}
\end{align}

An MZM satisfies $\mathcal{A} \bm{u}=0$, where $\mathcal{A}$ is given by
\refeq{AmatrixExplicit} with $h=0$ so, 
\begin{widetext}
\begin{equation}
\begin{pmatrix}
0 & 0 & 0 & -J(1-\alpha) & 0 & 0 & 0&0&\cdots \\
0 & 0 & J(1+\alpha) & 0 & 0 & 0 &0&0& \cdots \\
0 & -J(1+\alpha) & 0 & 0 & 0 & -J(1-\alpha)& 0 &0& \cdots \\
J(1-\alpha) & 0 & 0 & 0 & J(1+\alpha) & 0 &0& 0&\cdots \\
0 & 0 & 0 & -J(1+\alpha) & 0 & 0& 0&-J(1-\alpha)&\cdots \\
0 & 0 & J(1-\alpha) & 0 & 0& 0 &J(1+\alpha)&0& \cdots \\
0 & 0 & 0 & 0& 0 & -J(1+\alpha)& 0&0&\cdots \\
0 & 0 & 0 & 0& J(1-\alpha) & 0& 0&0&\cdots \\
\vdots & \vdots & \vdots & \vdots & \vdots & \vdots& \vdots &\vdots& \ddots
\end{pmatrix}
\begin{pmatrix}
r_1\\
0\\
0\\
s_1\\
r_2\\
0\\
0\\
s_2\\
\vdots
\end{pmatrix}=0.
\label{eq:AmatrixExplicitH0_X}
\end{equation}
\end{widetext}

For $\alpha\ne 1$, the first row in \refeq{AmatrixExplicitH0_X} gives us $s_1=0$. The fifth row yields
\begin{equation}
    J(1+\alpha) s_1 + J(1-\alpha) s_2 =0,
\end{equation}
so recursively $s_n=0$ for all $n$. For $\alpha=1$, the fifth and subsequent rows yield the same result.

The fourth row of \refeq{AmatrixExplicitH0_X} gives us
\begin{equation}
    J(1-\alpha) r_1 + J(1+\alpha) r_2 =0
\end{equation}
The recursion relation coupling this and subsequent values of $r_n$ is
\begin{equation}
    r_{n+1}=- \frac{1-\alpha}{1+\alpha} r_n= -\rho\, r_n. 
\end{equation}

For $0<\alpha\le1$, $0\le\rho<1$, so the amplitudes  are square summable. 
We can choose $r_1=1$ so $r_n=(-\rho)^{n-1}$, and let $w_0$ be an overall normalization constant. The
normalized MZM is
\begin{align}
\Ket{0_{\text{X}}}
= \sqrt{w_0}\sum_{n=0}^{\infty}(-\rho)^n \Ket{T_{2n+1}}\\
w_0=1-\rho^2=\frac{4\alpha}{(1+\alpha)^2},
\label{eq:no_field_normalized_zero}
\end{align}
and 
\begin{equation}
    \Braket{0_{\text{X}}| T_1} = \sqrt{w_0}, \qquad |\Braket{0_{\text{X}}| T_1}|^2=w_0.
\end{equation}
For $h=0$, the corresponding probability for cell (qubit) $k$ is nonzero only for odd cells:
\begin{equation}
p_{2k-1}^{0}=w_0\rho^{2(k-1)},
\qquad
p_{2k}^{0}=0.
\label{eq:no_field_p0}
\end{equation}

Equation (\ref{eq:x_sat_expanded}) remains valid for $h=0$, so 
\begin{align}
\frac{[C_{k,\mathrm{sat}}^X(\theta)]^2}{4}
= 1- w_0 \left[ p_k^0\cos^2\theta   +\sum_{m=1}^{k-1}   p^0_m \right].
\label{eq:x_sat_expanded_0field}
\end{align}

Using Equations (\ref{eq:no_field_normalized_zero})-(\ref{eq:no_field_p0})
then gives
\begin{align}
C_{2\ell,\mathrm{sat}}^X
&=2\sqrt{\rho^2+w_0\rho^{2\ell}},
\label{eq:no_field_CX_even}
\\
\frac{[C_{2\ell-1,\mathrm{sat}}^X(\theta)]^2}{4}
&=\rho^2+w_0\rho^{2(\ell-1)}
\left(\sin^2\theta+\rho^2\cos^2\theta\right).
\label{eq:no_field_CX_odd}
\end{align}
This angular dependence is  visible for $k=1$ and $k=3$   in \reffig{CXYnoHofT_Jp1p5_Nq50_Tf2_alpha0p5}(a) and (e). For $k>>1$ (whether even or odd) and $0<\alpha<1$, the angle-dependent terms vanish because $\rho<1$ and we have 
\begin{align}
C_{\mathrm{sat}}^X =2 \left( \frac{1-\alpha}{1+\alpha}\right),
\label{eq:no_field_CX_klarge}
\end{align}
as seen in \reffig{CXYnoHtsnaps_Jp1p5_alpha0p5}. In that example $\alpha=0.5$ and  the observed saturation to a value of 2/3 is given by \refeq{no_field_CX_klarge}.


\subsection{Zero-field saturation values of $C^Y$ \label{sec:SatZeroFieldCY}}
We now look for an MZM corresponding to the chain in \refeq{B1Sequence} which begins at $\Ket{B_1}$, and so has the form
\begin{align}
\Ket{0_{\text{Y}}}
&= \sum_{n=1}^{\infty}
\left[   r_n  \Ket{B_{2n-1}} + s_n \Ket{T_{2n}} \right],
\end{align}
or, in terms of the  single-particle basis $\{\Ket{j}\},\, j=1,2,3,\ldots$,  
\begin{align}
\Ket{0_{\text{Y}}}&=  \sum_{n=1}^{\infty}
\left[   r_n  \Ket{4n-2} + s_n \Ket{4n-1} \right].
\label{eq:no_field_zero_general_Y}
\end{align}

Thus, an MZM would satisfy $\mathcal{A} \bm{u}=0$, or
\begin{widetext}
\begin{equation}
\begin{pmatrix}
0 & 0 & 0 & -J(1-\alpha) & 0 & 0 & 0&\cdots \\
0 & 0 & J(1+\alpha) & 0 & 0 & 0 &0& \cdots \\
0 & -J(1+\alpha) & 0 & 0 & 0 & -J(1-\alpha)& 0 & \cdots \\
J(1-\alpha) & 0 & 0 & 0 & J(1+\alpha) & 0 &0& \cdots \\
0 & 0 & 0 & -J(1+\alpha) & 0 & 0& 0&\cdots \\
0 & 0 & J(1-\alpha) & 0 & 0& 0 &J(1+\alpha)& \cdots \\
0 & 0 & 0 & 0& 0 & -J(1+\alpha)& 0&\cdots \\
\vdots & \vdots & \vdots & \vdots & \vdots & \vdots &\vdots& \ddots
\end{pmatrix}
\begin{pmatrix}
0\\
r_1\\
s_1\\
0\\
0\\
r_2\\
s_2\\
\vdots
\end{pmatrix}=0.
\label{eq:AmatrixExplicitH0_Y}
\end{equation}
\end{widetext}

The second row of \refeq{AmatrixExplicitH0_Y} gives $J(1+\alpha)s_1=0$, so $s_1=0$.
Row 6 yields
\begin{equation}
    J(1-\alpha) s_1 + J(1+\alpha) s_2=0,
\end{equation}
and so, $s_2=0$. The remaining rows involving $s_n$ then recursively give $s_n=0$ for all $n$.

The third row of \refeq{AmatrixExplicitH0_Y} gives
\begin{equation}
-J(1+\alpha)r_1 - J(1-\alpha)r_2 = 0.
\end{equation}
The corresponding recurrence relationship for this and subsequent rows coupling values of $r_n$ is
\begin{equation}
\left| \frac{r_{n+1}}{r_n}\right| = \frac{1+\alpha}{1-\alpha}.
\label{eq:no_field_Y_ratio}
\end{equation}
For $0\le\alpha< 1$, this ratio is greater than or equal to 1, so the state cannot be normalized.  We can conclude therefore that no  MZM $\Ket{0_{\text{Y}}}$  exists, so the zero-field saturation value of the correlation function is
\begin{equation}
   C^Y_{k,\text{sat}}(\theta)= C^Y_{\text{sat}}=2,
\end{equation}
in agreement with the example in \reffig{CXYnoHtsnaps_Jp1p5_alpha0p5}.

\subsection{Ising limit in zero field \label{sec:SatZeroFieldIsing}}
This zero-field Ising  behavior, when $\alpha=1$ and $h=0$, seen in \reffig{FigureCXYnoHofT_Jp1p5_Nq50_Tf2_alpha1} is now easily understood in terms of the single-particle tight-binding model of \reffig{CreutzLadder}. Because $\alpha=1$, the first site is completely disconnected from the rest of the chain. The single-particle state $\psi_1$ is then time independent and \refeq{probability_complement_expanded} yields $C^X_1(\theta,t)=2|\sin{\theta}|$ as seen in \reffig{FigureCXYnoHofT_Jp1p5_Nq50_Tf2_alpha1} (a). 
Sites 2 and 3 form an isolated dimer with $C^Y(\theta,t)$ calculated by putting the particle initially on site 2. The oscillations seen in  \reffig{FigureCXYnoHofT_Jp1p5_Nq50_Tf2_alpha1}(b) and (d) manifest the Rabi oscillations of probability between the two sites with no saturation behavior. In neither case can correlations move down the chain.

\section{Discussion and conclusions \label{sec:Discussion}}

We have introduced the angle-dependent Lieb-Robinson correlation functions $C_k^X(\theta,t)$ and $C_k^Y(\theta,t)$  for a qubit chain. These quantities are state-independent  quantum correlation functions  that capture the extent to which the first qubit and the $k^{th}$ qubit have made quantum contact with each other after time $t$.  They quantify the spreading of the boundary operators $X_1(t)$ and $Y_1(t)$  as detected by a local operator $V_k(\theta)$ on qubit $k$.

Using the Majorana basis, these LR correlation functions can be calculated directly, not just bounded. We have shown a resulting closed-form solution in \refeq{CXYgeneral}, which is valid for any Hamiltonian that is quadratic in Majorana operators. 

The method is extremely efficient in that it requires calculating the exponential of a matrix of dimension $2N_q \times 2N_q$ while representing an operator on the chain directly would require a  $2^{N_q}\times 2^{N_q}$  matrix.  Calculating the results shown in \reffig{FigureCXYtsnaps_Jp4p5_alpha0p9_103050} for a 500-qubit chain  requires about 2 seconds on a desktop computer, and less than 9 seconds for a chain of 1000 qubits. This efficiency exploits the fact that for a quadratic Hamiltonian  the relevant operator growth is  restricted to the single Majorana subspace, as evident in \refeq{LinearMajoranaSubspace}, rather than expanding into the whole operator space.

For the XY model given by \refeq{xy_spin_hamiltonian}, the quantum correlation develops as a helical wave that moves down the chain. The propagating front moves at the velocity of the fastest quasiparticle excitation. We have explored the behavior of $C^X$ and $C^Y$ for various values of the Hamiltonian parameters $\alpha$ and $h$. As the front moves down the chain, the values of the correlation functions for qubits behind it saturate in time  deep in the bulk at  $C^X_{\text{sat}}$ and $C^Y_{\text{sat}}$, which are not necessarily identical and which depend on the Hamiltonian parameters.  At zero field, the angular pattern no longer rotates, but the correlation front still  propagates down the chain, except in the Ising limit.

We have shown how the solution of this many-body problem can be mapped onto a single-particle problem.  The Lieb-Robinson correlation functions can then be calculated from the Schr\"odinger time-evolution of a single-particle wavefunction on a tight-binding lattice using \refeq{probability_complement_expanded},   given specific initial conditions. For the XY model, the lattice has the topology of a generalized Creutz ladder. 

The mapping to the single-particle problem proves useful in understanding the angular dependence and  saturation values of the correlation functions. Majorana zero modes are present for some values of the parameters and these localized modes trap some of the single-particle probability density. Calculating the overlap between the initial states and these modes enables the direct calculation of the saturation values in the long-time limit away from the edge. For $h>0$, $J'>1$, and $0<\alpha \le 1$,
\begin{align}
w &=
\frac{4\alpha}{(1+\alpha)^2}
\left(1-\frac{1}{{J'}^2}\right)\nonumber \\ 
C^X_{\text{sat}}&=2\sqrt{1-w}, \quad C^Y_{\text{sat}}=2.
\label{eq:summary}
\end{align}

These results also explain the previously noted Ising result of saturation to $2/J'$. In the zero-field Ising chain, the $X_1$ source occupies an isolated site and its correlations are time independent. The $Y_1$ source occupies an isolated dimer and produces persistent oscillations on the first two qubits. In neither case  is there propagation down the chain.

The mapping of the many-body problem to a single-particle problem and the connection to the Lieb-Robinson correlation functions would hold for any quadratic Majorana Hamiltonian and so could be employed to study other spin models. Further extensions beyond the nearest-neighbor interactions remain to be explored.

\section*{Data Availability}

This is a purely mathematical work and no data was created or analyzed in this study. All figures can be reproduced directly from the presented equations.

\section*{AI Use Disclosure}
OpenAI ChatGPT 6.2 Astra was used to review the manuscript to confirm the mathematical results, check for omissions or notational inconsistencies, and to suggest wording improvements. All text and equations were written and typeset by the authors. No figures were created by an AI.



%

\end{document}